%% file: main.tex
\documentclass[11pt,letterpaper]{article}
\usepackage{arxiv_preprint}

\input{math_commands.tex}

\usepackage[hidelinks,bookmarksnumbered]{hyperref}
\usepackage{url}
\usepackage{booktabs}
\usepackage{amsfonts}
\usepackage{nicefrac}
\usepackage{microtype}
\usepackage{xcolor}
\usepackage{graphicx}
\usepackage{subcaption}
\usepackage{amsmath}
\usepackage{amssymb}
\usepackage{mathtools}
\usepackage{amsthm}
\usepackage{multirow}
\usepackage{tabularx}
\usepackage{stfloats}
\usepackage{float}
\usepackage{placeins}
\usepackage[capitalize,noabbrev]{cleveref}

\theoremstyle{plain}

\theoremstyle{definition}

\theoremstyle{remark}

\title{Directed Multi-Relational GCNs for Premise Selection in Lean}

\input{authors.tex}
\date{}

\hypersetup{pdftitle={Directed Multi-Relational GCNs for Premise Selection in Lean},pdfauthor={Shu Miao, Zichen Wang, Anjie Dong, Yishan Wu, Zaiwen Wen},pdfsubject={Research preprint}}

\begin{document}

\maketitle
\begin{abstract}
Premise selection is a central bottleneck for interactive theorem proving over
large formal libraries. Semantic similarity can miss syntactic roles
that govern premise applicability, while Lean elaboration can give similar
expressions different tree representations through implicit arguments and
typeclass evidence. We present R-DGCN, which learns from expression graphs
designed to reduce this variation while retaining role distinctions.
Retrieval preprocessing reduces recurring expression-tree variation. Typed edges
encode constructor-field roles, and paired reverse edges expose
subterms to their surrounding context. A relation-specific graph convolutional
encoder combines mean and attention pooling to capture global structure and
emphasize informative nodes in shared query--theorem embeddings. Precomputed
theorem embeddings support retrieval, followed by directed
collapse-match (CM) reranking that refines learned similarity using explicit
structural coverage. Retrieval comparisons show complementary
benefits from learned and structural scores, with recall gains most consistent
at larger retrieval cutoffs. Precomputed theorem embeddings enable low online
retrieval latency.
\end{abstract}

\section{Introduction}
Premise selection and theorem retrieval are recurring tasks in automated and interactive theorem proving: given a proof state or goal, a system retrieves a small set of potentially useful lemmas from a large theorem library under latency-sensitive constraints \citep{yang2023leandojo, kuhlwein2012premise, bansal2019holist}. Retrieval is a bottleneck for data-driven theorem proving and mathematical formalization \citep{yang2024formalreasoning, li2024dl4tpsurvey}. The same task occurs in proof assistants such as Lean \citep{moura2015lean, ullrich2021lean4}, Coq \citep{barras1999coq}, Isabelle \citep{paulson1994isabelle}, HOL Light \citep{harrison1996hollight}, and Metamath \citep{megill2019metamath}. The expanding Lean libraries \textsc{Mathlib} \citep{mathlib2020} and Optlib \citep{li2025blockopt, li2025kkt, li2024complexity} increase the scale of this retrieval setting. Prior work addresses this retrieval bottleneck from several directions including semantic search tools, learned premise ranking, structure-aware matching, and retrieval-augmented proving. Lean search tools such as Lean State Search \citep{tao2025premiseretriever}, Loogle! \citep{breitner2024loogle}, Moogle \citep{morph2023moogle}, LeanExplore \citep{asher2025leanexplore}, LeanSearch \citep{gao2024leansearch}, and LeanFinder \citep{lu2025leanfinder} retrieve theorems through semantic, informal, or intent-aware representations of proof states, theorem statements, or mathematical expressions. Beyond semantic search tools, learning-based premise selection encodes conjectures and premises into a shared representation space for scalable ranking or approximate nearest-neighbor retrieval \citep{irving2016deepmath, wang2017deepgraph, bansal2019holist}, supported by benchmarks and environments such as HolStep \citep{kaliszyk2017holstep}, higher-order logic graph representations \citep{paliwal2020graphhol}, and datasets for premise recommendation and mathematical formalization \citep{bauer2023mlfmf}. Retrieval-augmented proving systems further connect premise selection with downstream proving pipelines. ReProver augments LLM-guided proving with retrieved premises, while LeanHammer integrates premise selection with translation to external automated theorem provers and proof reconstruction \citep{yang2023leandojo,zhu2025leanhammer}. Structure-aware approaches such as Tree-based Search \citep{wang2025treebasedlean4} use explicit matching over Lean expression trees. Role-aware graph representations further distinguish constructor field positions such as functions, arguments, binder types, and bodies.

Lean elaboration makes implicit arguments, universe parameters, and coercions
explicit in kernel terms \citep{moura2015elaboration,ullrich2021lean4}, while
typeclass resolution synthesizes instance arguments
\citep{selsam2020tabled,baanen2022use}. Lean exposes these expressions as
structured terms with applications and binders through its metaprogramming
interface \citep{moura2015lean,ebner2017metaprogramming}. The inserted arguments,
instance evidence, and wrapper nodes can introduce recurring variation in
expression trees. At the same time, structural ranking cues are role-sensitive:
the same subterm can carry different information depending on whether it appears
as an operator, operand, binder type, hypothesis, or goal body. Retrieval
representations should therefore reduce recurring elaboration-induced variation
while preserving syntactic roles.

We present R-DGCN, a Lean-specific hybrid retrieval system that combines
role-aware expression graphs with learned similarity and explicit structural
matching. Query and theorem
expressions undergo deterministic canonicalization of guarded unused binders,
typeclass wrappers, and small-literal arithmetic, followed by
common-subexpression elimination (CSE) following
Tree-based Search~\citep{wang2025treebasedlean4}. The resulting expressions are
represented as directed graphs whose typed edges distinguish constructor-field
roles, with paired reverse relations carrying parent context to subterms.
A relational GCN applies relation-specific message passing and combines
mean and attention pooling to produce query and theorem embeddings.
Contrastive training on theorem-use pairs aligns these embeddings for cosine
retrieval. Theorem embeddings are precomputed offline and each online query is
encoded once and scored against the theorem matrix. State-visible declarations
are retained before ranking and semantic-shortlist construction. Building on
the CM formulation of Tree-based Search, we define
weighted directional coverage of a theorem tree by the query, using
label-dependent weights and leaf-matching rules that depend on node type.
The final ranking combines this structural coverage with learned similarity
on the shortlist. An optional identifier-overlap signal supplies lexical cues
for human-facing search. The central design combines Lean-specific preprocessing
and a constructor-field relation schema with dense cosine scoring over
precomputed theorem embeddings and weighted structural reranking. Controlled comparisons
evaluate the encoder and the complementarity of the learned and structural
scores. Our main contributions are as follows.

\textbf{(i) Lean-specific retrieval preprocessing.}
We design a deterministic pipeline combining unused binder
simplification, typeclass wrapper stripping and bounded small-literal
arithmetic normalization for graph construction. These steps reduce variation in elaborated binder, instance evidence, and operator
forms, giving the graph encoder a common syntactic
representation for comparing queries and theorem statements. The source kernel expressions remain unchanged for Lean
checking.

\textbf{(ii) Role-aware directed representation.}
We define a relation schema from Lean constructor fields and pair each role
with a reverse edge. The relational GCN encodes these graphs while retaining
operator and binder--body distinctions.
Paired reverse relations let subterms incorporate their context,
so the learned representation reflects both local structure and its role
within the expression.

\textbf{(iii) Hybrid retrieval with structural coverage.}
We design a new weighted CM score with label-dependent weights and
node-type-specific leaf-matching rules, and combine its directional coverage
with learned similarity for shortlist reranking. Label weights emphasize
constants and literals, while the leaf rules accommodate variation in variable
and instance subtrees. Directional coverage measures how much of a candidate
theorem's structure is represented in the query, complementing global embedding
similarity with explicit structural correspondence.

\begin{figure}[ht]
  \centering
  \includegraphics[width=0.97\linewidth]{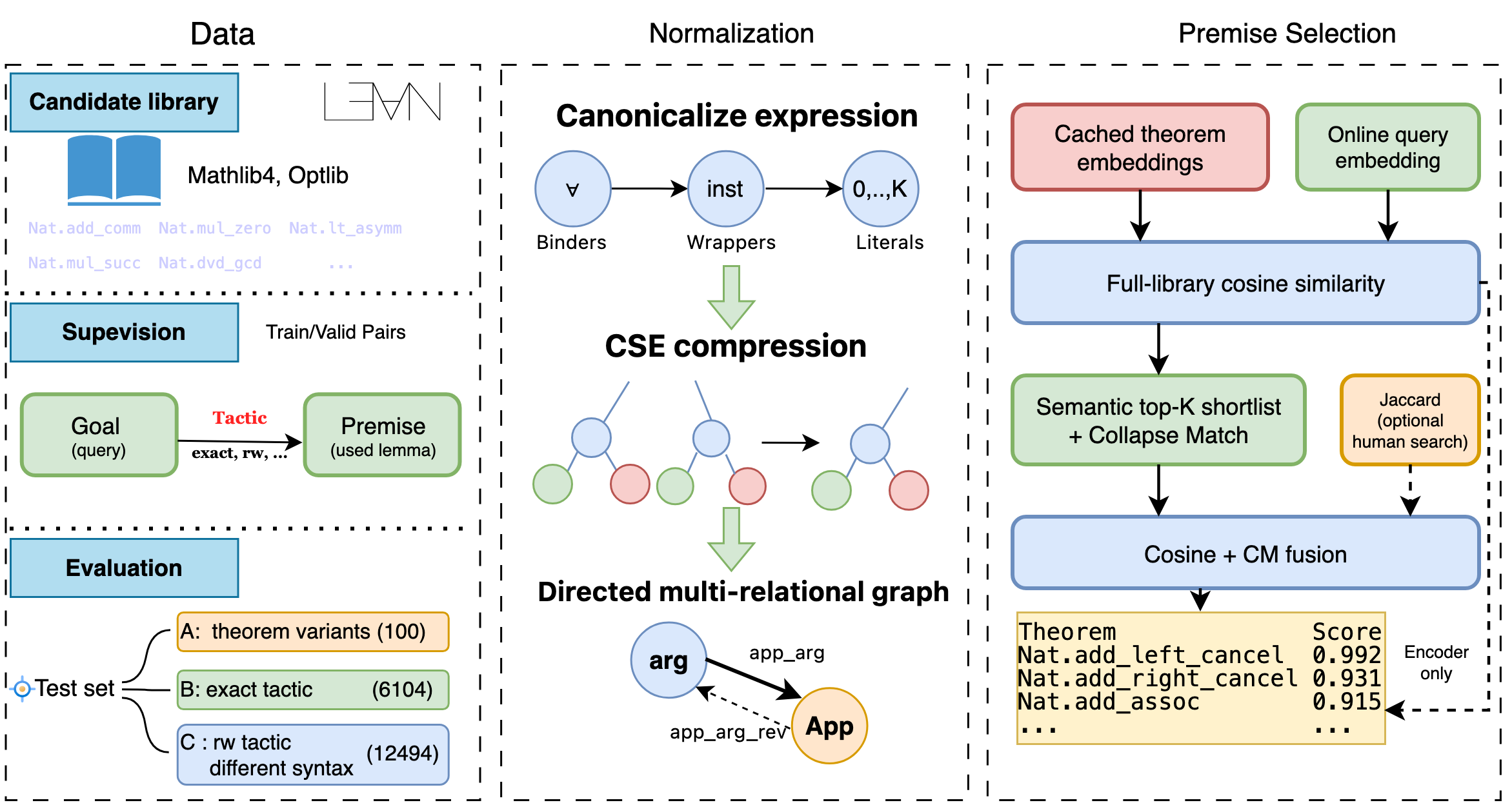}
  \caption{R-DGCN retrieval with offline theorem embeddings and online query
  encoding.}
  \label{fig:rdgcn_overview}
  
\end{figure}

\section{Preliminaries}
\label{sec:prelim}

\subsection{Lean Expressions and Retrieval Representation}
\label{sec:prelim_leanexpr}

Lean represents theorem statements and proof goals as kernel-checked typed
expressions produced by elaboration \citep{moura2015lean, ullrich2021lean4}.
We view an expression $e$ as an AST $T(e)$ whose nodes correspond to core
constructors such as applications, binders, constants, literals, and variable
references. Retrieval over Lean expressions must handle elaboration-induced surface
variation, such as implicit arguments and typeclass evidence, together with
the structural variation introduced by binders and variable references.

\paragraph{Premise retrieval setting.}
The base proof-state record is captured immediately before a theorem-using
tactic step and contains the target and local context. Reverting the local
hypotheses gives a goal-side expression that is then processed by the same
canonicalization pipeline used for theorem statements. Both benchmark ranking
and online search use this query representation.

Given such a query expression
$e_q$ and a fixed theorem library
$\mathcal{D}=\{e_1,\dots,e_N\}$, we use $e_c\in\mathcal{D}$ for a theorem
premise and write $\tilde e_q$ and $\tilde e_c$ when referring explicitly to
their canonicalized forms. Their canonicalized syntax trees are denoted by
$T_q=T(\tilde e_q)$ and $T_c=T(\tilde e_c)$. Premise retrieval ranks
theorem entries by a scoring function $s(e_q,e_c)$ so that useful premises appear
in the top-$k$ results. We evaluate rankings against theorem-use supervision
extracted from Lean proof traces.

\subsection{Directed Multi-Relational Graph Formulation}
\label{sec:prelim_graph}

\paragraph{Graph structure and directionality.}
For an expression $e$ with syntax tree $T(e)$, we write its directed
multi-relational graph as
$G(e)=(V,E,\mathcal{R})$, where $V$ is the node set, $\mathcal{R}$ is a finite
set of relation types, and each typed edge $(u,v,r)\in E$ connects two nodes
with relation $r\in\mathcal{R}$. The relation type records the structural role
of the edge.
For a query--theorem pair, we abbreviate canonicalized role-aware
graphs as $G_q=G(\tilde e_q)$ and $G_c=G(\tilde e_c)$.
Forward edges run from child nodes to parent nodes for bottom-up composition.
For every forward relation $r$, we also
introduce a distinct reverse relation $r^{\mathrm{rev}}$, yielding
$\mathcal{R}^{\pm}=\mathcal{R}\cup\{r^{\mathrm{rev}}:r\in\mathcal{R}\}$.
Each reverse relation has its own encoder parameters to propagate context
from larger expressions back to their subterms.

\paragraph{Node labels and graph embeddings.}
Each node $v$ has a normalized discrete label $\ell(v)$ recording its constructor
category and payload when applicable. A vocabulary map $\phi$ initializes node
features by embedding lookup, $\mathbf{x}_v=\mathbf{E}[\phi(\ell(v))]$. A graph
encoder $f_\theta$ maintains a hidden state $\mathbf{h}_v^{(\ell)}$ for node
$v$ at layer $\ell$ and maps $G(e)$ to an expression embedding
$\mathbf{z}_e=f_\theta(G(e))$. We write $\hat{\mathbf{z}}_e$ for its
$L_2$-normalized form, which serves as the learned similarity interface for
premise retrieval. The Lean-specific relation inventory and labels are
described in Section~\ref{sec:canon_graph_graph}.

\section{Canonicalization and Role-Aware
Representation}
\subsection{Canonicalization of Lean Expressions}
\label{sec:canon_graph_canon}

Lean elaboration can produce varied expression trees for retrieval. We therefore
apply a deterministic, retrieval-oriented structural abstraction before graph
construction,
$\tilde e=\mathcal{N}_{\mathrm{arith}}(\mathcal{N}_{\mathrm{wrap}}(
\mathcal{N}_{\mathrm{bind}}(e)))$,
where $\mathcal{N}_{\mathrm{bind}}$, $\mathcal{N}_{\mathrm{wrap}}$, and
$\mathcal{N}_{\mathrm{arith}}$ are fixed rewrite families. The same rules are
applied to training, evaluation, and theorem statements. They define the
syntactic representation used for graph encoding and structural ranking.
The source kernel expressions remain unchanged and are retained
for Lean checking and evaluation. Appendix~\ref{sec:appendix_canon} lists the
fixed rewrite rules and their structural effects.

\paragraph{Binder simplification.}
In the retrieval representation, we simplify an unused binder by
$(\forall x:A,\;b)\longmapsto b$ when the body $b$ does not use $x$ and
the binder type $A$ satisfies a fixed syntactic guard. Removing the binder
also lowers de~Bruijn indices that refer to enclosing binders, preserving
the scope of variable references. Appendix~\ref{sec:appendix_canon}
specifies the guard and index adjustment.

\paragraph{Typeclass wrapper canonicalization.}
Lean elaborates overloaded notation through typeclass interfaces. The wrapper
step strips selected Nat-level instance-evidence subtrees when the head,
arity, type arguments, and name-suffix pattern match. For example,
$\texttt{LT.lt}\;\texttt{Nat}\;\texttt{Nat.instLTNat}\;x\;y$ becomes
$\texttt{Nat.lt}\;x\;y$. This represents a matching application by its operator and operands for
retrieval. Appendix~\ref{sec:appendix_wrapper_strip} gives the complete trigger
list and rewrite forms.

\paragraph{Small-literal arithmetic normalization.}
After wrapper canonicalization, natural-number additions with small literal
offsets are rewritten as
$\texttt{Nat.add}\;t\;\bar{k}\longmapsto\texttt{Nat.succ}^{\,k}(t)$
for $1\leq k\leq K_{\mathrm{lit}}=10$,
where $k$ is a natural number literal and $\texttt{Nat.succ}^{\,k}$
denotes $k$ successor applications. For example,
$\texttt{Nat.add}\;x\;2$ becomes
$\texttt{Nat.succ}(\texttt{Nat.succ}(x))$.
This gives small offsets a common syntactic form for structural comparison and
larger literals and non-matching forms remain unchanged.

\subsection{Role-Aware Directed Multi-Relational Graph Construction}
\label{sec:canon_graph_graph}

After preprocessing, we apply common-subexpression elimination (CSE), following
Tree-based Search~\citep{wang2025treebasedlean4}, to queries and theorem
statements. Repeated non-constant subexpressions are replaced by variable
placeholders within the serialized syntax tree, with each occurrence stored
as a separate leaf. CM uses this compressed tree, and graph construction
assigns typed edges to its constructor-field links using the formulation in
Section~\ref{sec:prelim_graph}. The resulting graphs are materialized offline for theorem entries and
constructed with the same schema for online queries.

\paragraph{Syntax-role mapping via constructor fields.}
To represent how a subexpression participates in its parent, we derive edge
types directly from Lean constructor fields. If a child node $u$ occupies
field $f$ of a parent node $v$ with constructor $\tau$, we add the typed edge
$(u,v,r_{\tau,f})$. The relation identifies the syntactic operation through
$\tau$ and the child's role through $f$, making both available to message
passing. Native binary \texttt{App} structure is retained: each application
has one \texttt{app\_fn} edge and one \texttt{app\_arg} edge.
\texttt{Lam} and \texttt{ForallE} distinguish binder types from bodies,
while \texttt{LetE} separates type, value, and body components. This schema lets the encoder learn
role-specific transformations when composing subterms, so a symbol's
contribution can depend on whether it appears as an operator, argument,
binder type, or body.

\paragraph{Paired reverse relations.}
The graph supports both the composition of subterms and the propagation of
their enclosing context. Forward edges run from child to parent, allowing a
constructor to aggregate information from its fields. For every forward
relation $r$, we add a reverse relation $r^{\mathrm{rev}}$. An
argument-to-application edge $(u\xrightarrow{\texttt{app\_arg}}v)$ is thus
paired with $(v\xrightarrow{\texttt{app\_arg\_rev}}u)$.
The encoder assigns separate transformations $\mathbf W_r^{(\ell)}$ and
$\mathbf W_{r^{\mathrm{rev}}}^{(\ell)}$ to the two directions, allowing
bottom-up composition and top-down contextualization to learn different
functions. Across successive layers, information can also pass between
fields through their shared parent: function-side features can reach an
argument along \texttt{app\_fn} followed by \texttt{app\_arg\_rev}.
A subterm can therefore be encoded using both its local structure and the
context in which it is used, with field identity retained along each step.

\paragraph{Structure-aware label abstraction and vocabulary control.}
Node labels supply symbol content, while edge relations specify its structural
use. We apply category-specific label normalization to share embeddings across
recurring expression patterns and control the vocabulary size. Internal nodes
retain their constructor categories, and constants retain a bounded namespace
suffix. Typeclass-instance constants are grouped into arithmetic, ordering,
divisibility, or other instances. Natural number literals use fine-grained
buckets up to the preprocessing bound and a shared overflow bucket and bound
variables use de~Bruijn-depth buckets ($0$, $1$, $2$, and $3+$), while free
and meta variables are de-identified. These choices expose constructor identity,
coarse literal magnitude, and binding depth to the encoder while reducing
dependence on expression-specific names. A single vocabulary built from the
canonicalized theorem corpus maps normalized labels to node embeddings, with
\texttt{<UNK>} handling unseen labels. Applying the same map to queries and
theorems provides a common node-feature space in which relation-specific
message passing combines symbol content with syntactic context.

\section{R-DGCN Retrieval and Fusion Ranking}
\label{sec:model_pipeline}

\begin{figure}[ht]
  \centering
  \includegraphics[width=0.98\linewidth]{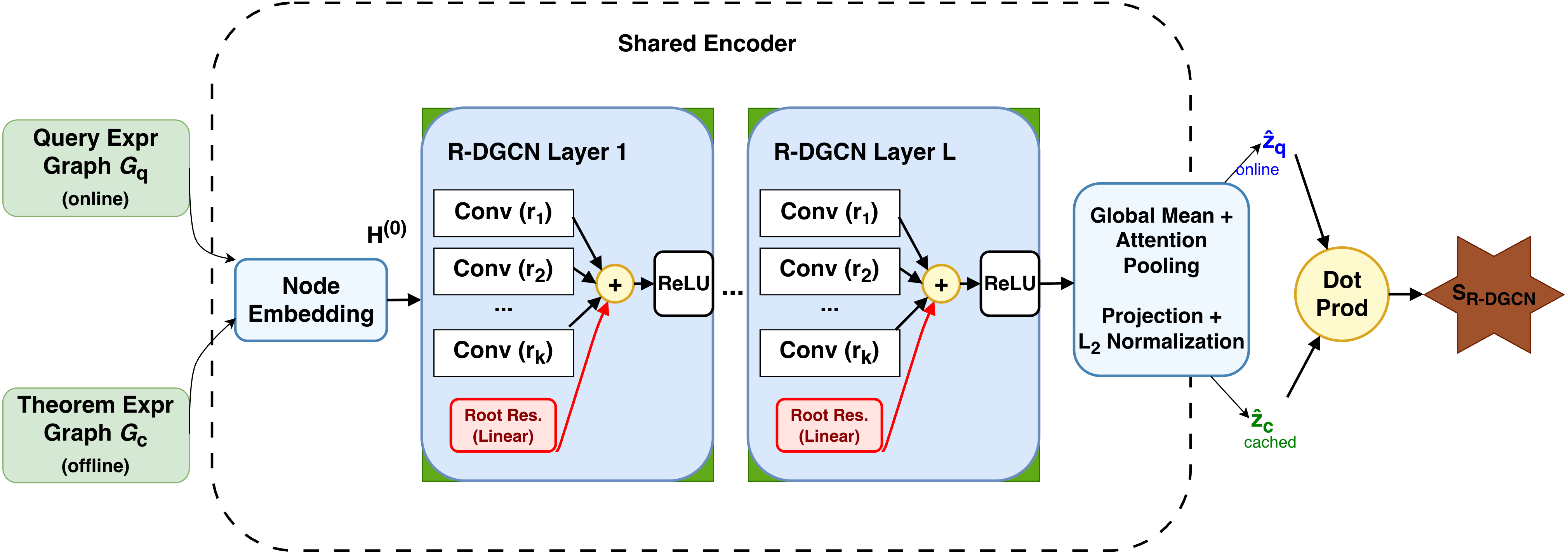}
  \caption{
  Shared R-DGCN encoder for offline theorem encoding and online query encoding.}
  \label{fig:rdgcn_arch}
  
\end{figure}

R-DGCN instantiates a relational GCN~\citep{schlichtkrull2018rgcn} on the
role-aware Lean graphs defined above. Retrieval scores the theorem embedding
matrix, filters each query to state-visible declarations, and optionally applies
CM reranking to the resulting semantic shortlist.
Figure~\ref{fig:rdgcn_arch} illustrates the encoder and scoring workflow.

\subsection{R-DGCN Encoder and Similarity Scoring}
\label{sec:model_pipeline_encoder}

\paragraph{Relation-specific message passing and node updates.}
Given a canonicalized expression graph
$G(\tilde e)=(V,E,\mathcal{R})$ with paired relations
$\mathcal{R}^{\pm}$, each node $v\in V$ is initialized by a label
embedding $\mathbf{h}^{(0)}_v=\mathbf{x}_v\in\mathbb{R}^{d}$.
For an $L$-layer encoder, messages at layer
$\ell\in\{0,\dots,L-1\}$ are aggregated separately
for each relation type. Let $\mathcal{N}_r(v)$ be the set of neighbors
$u$ with a directed edge of type $r$ from $u$ to $v$, and let
$c_{v,r}=\max(1,|\mathcal{N}_r(v)|)$ denote the relation-specific
normalization. We compute
\begin{equation}
\mathbf{m}_v^{(\ell)}
=
\sum_{r\in\mathcal{R}^{\pm}}
\sum_{u\in\mathcal{N}_r(v)}
\frac{1}{c_{v,r}}\,
\mathbf{W}_r^{(\ell)}
\mathbf{h}_u^{(\ell)},
\label{eq:rdgcn_msg}
\end{equation}
where $\mathbf{W}_r^{(\ell)}\in\mathbb{R}^{d_{\ell+1}\times d_\ell}$
is a learnable transformation for relation $r$ at layer $\ell$. The directed multi-relational convolutions are applied without relation-level
self-loops, so Eq.~(\ref{eq:rdgcn_msg}) aggregates only typed neighbor
information. To retain each node's own features,
we add an explicit root residual at every layer:
\(\tilde{\mathbf{h}}_{v}^{(\ell+1)} =
\mathbf{m}_{v}^{(\ell)} +
\mathbf{W}_{\mathrm{self}}^{(\ell)}\mathbf{h}_{v}^{(\ell)}\).
The result is then passed through BatchNorm and ReLU.

\paragraph{Pooling and similarity scoring.}
For premise selection, the final-layer node states
$\{\mathbf{h}_v^{(L)}\}_{v\in V}$ are summarized by two complementary pooling
operators. Mean pooling captures the global expression shape:
\(\mathbf{z}_{\mathrm{mean}} =
\frac{1}{|V|}\sum_{v\in V}\mathbf{h}_v^{(L)}\).
To focus on structural anchors such as constants, predicates, and literals, we
also compute attention weights. A small feed-forward scorer produces
$s_v=\mathbf{w}_2^\top
\mathrm{ReLU}(\mathbf{W}_1\mathbf{h}_v^{(L)})$, which is normalized as
$a_v=\exp(s_v)/\sum_{u\in V}\exp(s_u)$. The attention readout is
\(\mathbf{z}_{\mathrm{att}} =
\sum_{v\in V}a_v\,\mathbf{h}_v^{(L)}\).
We concatenate $[\mathbf{z}_{\mathrm{mean}};\mathbf{z}_{\mathrm{att}}]$ and
apply a two-layer projection with a ReLU nonlinearity. The output is
$L_2$-normalized to obtain the final expression embedding
$\hat{\mathbf{z}}_e$.

For a query expression $e_q$ and a theorem expression $e_c$, the
graph-embedding similarity is the cosine score
$ S_{\mathrm{R\text{-}DGCN}}(e_q,e_c)
=
\hat{\mathbf{z}}_{e_q}^{\top}
\hat{\mathbf{z}}_{e_c}.
$
Theorem embeddings are precomputed with the same preprocessing and checkpoint
and stacked in frozen order as
$\hat{\mathbf{Z}}_{\mathcal D}\in\mathbb{R}^{218415\times64}$.
Only the query is encoded online. Similarity scores are
\begin{equation}
\mathbf r=\hat{\mathbf{Z}}_{\mathcal D}\hat{\mathbf z}_{e_q}
\in\mathbb{R}^{|\mathcal D|}.
\label{eq:full_library_scores}
\end{equation}
Encoder-only retrieval ranks by cosine, breaking ties by theorem order.
Fusion uses $S_{\mathrm{emb}}=(S_{\mathrm{R\text{-}DGCN}}+1)/2\in[0,1]$.

\paragraph{Training objective.}
For a batch of queries with normalized embeddings $\hat{\mathbf q}_i$
and candidate premises with embeddings $\hat{\mathbf p}_j$, define
$s_{ij}=\hat{\mathbf q}_i^\top\hat{\mathbf p}_j/\tau$, with $\tau=0.07$.
Let $\mathcal P_i$ be the set of candidate columns whose premise identifiers
are known positives for query $i$, and let $\mathcal N_i$ be the remaining
sampled columns. The multi-positive InfoNCE objective is
$\mathcal L=-B^{-1}\sum_{i=1}^{B}\log
\frac{\sum_{j\in\mathcal P_i}\exp(s_{ij})}
{\sum_{j\in\mathcal P_i\cup\mathcal N_i}\exp(s_{ij})}$.
Each $\mathcal N_i$ contains up to 32 premise-unique negatives from the query's node-count bucket,
selected by the fixed WL-guided hard/easy policy
(Appendix~\ref{sec:appendix_negative}).

\subsection{Retrieval and Fusion Ranking}
\label{sec:model_pipeline_fusion}

\paragraph{Lean-aware token overlap.}
Qualified Lean declaration identifiers often encode useful library-level information through
namespaces and conventional lemma suffixes. When a human or search interface
explicitly supplies such an identifier-like query, we tokenize it by
splitting namespace segments, underscores, CamelCase fragments, and common
lemma-shape tokens such as comm, assoc, left/right, and inj/surj. Let $\tau(\cdot)$ denote the resulting
token set, and let $\iota_q$ and $\iota_c$ denote the supplied query identifier
and theorem declaration identifier. The identifier-overlap score is
\(S_{\mathrm{Jac}}(\iota_q,\iota_c) =
\frac{|\,\tau(\iota_q)\cap\tau(\iota_c)\,|}
{|\,\tau(\iota_q)\cup\tau(\iota_c)\,|}\).
This Jaccard signal captures namespace, API-family, domain, object-type, and
operation cues. In identifier-assisted human search, it provides an auxiliary
lexical feature for bounded reranking alongside the structural scores.

\paragraph{Directed collapse-match.}
Building on the CM formulation of \citet{wang2025treebasedlean4}, we define
weighted directional coverage of the theorem tree by the query tree, using
label-dependent node weights on canonicalized syntax trees. Variable and
instance leaves contribute their weight for any
nonempty query subtree. Other leaves contribute their weight when the same
label occurs in that subtree. This explicit
structural signal complements learned R-DGCN similarity. Let $T_q$ and
$T_c$ denote the query and theorem trees, and let
$\operatorname{Match}(T_q,T_c)$ be the maximum covered theorem weight under
the admissible query-side collapses. With
$W(T_c)=\sum_{v\in T_c}w(\ell(v))$ denoting the total theorem-tree weight,
we define
\begin{equation}
S_{\mathrm{CM}}(T_q,T_c)
=
\frac{\operatorname{Match}(T_q,T_c)}{W(T_c)}.
\label{eq:cm_def}
\end{equation}
Appendix~\ref{sec:appendix_retrieval_cm} gives the label comparisons, leaf rules, weights,
recursion, and memoization. Within $\mathcal C_{\mathrm{emb}}^K(e_q)$, the fusion score combines
the embedding score with directed collapse-match using coefficients
$\alpha$ and $\gamma$:
\(
S_{\mathrm{fuse}}(e_q,e_c)
=
\alpha\, S_{\mathrm{emb}}(e_q,e_c)
+
\gamma\, S_{\mathrm{CM}}(T_q,T_c),
\)
with $(\alpha,\gamma)=(0.7,0.2)$. When a user explicitly supplies an
identifier for human search, the optional identifier-assisted mode augments
this score with coefficient $\beta$:
\(
S(e_q,e_c)
=S_{\mathrm{fuse}}(e_q,e_c)
+\beta\,S_{\mathrm{Jac}}(\iota_q,\iota_c),
\)
with $\beta=0.1$.

\section{Numerical Experiments}
\label{sec:experiments}

\subsection{Data and Evaluation Setup}
\label{sec:exp_setup}
The theorem library contains $|\mathcal{D}|=218{,}415$ valid mathematical
theorems extracted from Lean4's Mathlib4 v4.27.0-rc1. Test-A contains 100 queries
and Test-B contains 6,104 queries, derived from
\citet{wang2025treebasedlean4} and updated to align with the Mathlib4 version
used in this work. Test-C contains 12,494 \texttt{rw} proof steps.
Evaluation query records are deduplicated by query declaration name.
Each evaluation unit is one retained query record with its recorded premise
label; the declaration name identifies the query's parent declaration.
Training and validation use a 90/10 record-level split of the selected
supervision pairs. Appendices~\ref{sec:appendix_data} and~\ref{sec:appendix_metrics}
give the data details and metric definitions. The ranking tables measure retrieval of the recorded premises from
state-visible candidates.
All R-DGCN benchmark results and controlled comparisons reported in
Tables~\ref{tab:main_results}--\ref{tab:seed_summary} are name-free: query
declaration identifiers are not exposed to the ranker, and $\beta=0$.
Query declaration names are retained as metadata for evaluation deduplication
and parent-declaration exclusion.

\paragraph{Tool-level reference comparison.}
Table~\ref{tab:main_results} compares R-DGCN with existing Lean search tools
across the three query sets, examining retrieval coverage and the positions of
relevant premises under the reported tool configurations. These are tool-level
reference results, and LeanPremise follows its native target-eligibility and
hit criteria (Appendix~\ref{sec:appendix_leanpremise_blacklist}).
The Tree-based Search Test-B results are evaluated on the current 6,104-query
manifest with Mathlib4 v4.27.0-rc1. Recall@$k$, Precision@$k$, F1@$k$, and nDCG@$k$
at $k\in\{1,5,10\}$, together with MRR, summarize these aspects.
Section~\ref{sec:exp_quality} examines individual design choices through
encoder comparisons and system ablations.

\begin{table}[t]
  \caption{Tool-level reference comparison on Test-A/B/C (\%).}
  \label{tab:main_results}
  \centering
  \scriptsize
  \setlength{\tabcolsep}{1.9pt}
  \renewcommand{\arraystretch}{1.15}
  \begin{tabular}{
    >{\centering\arraybackslash}p{0.060\textwidth}
    >{\raggedright\arraybackslash}p{0.150\textwidth}
    *{12}{>{\centering\arraybackslash}p{0.048\textwidth}}
    >{\centering\arraybackslash}p{0.054\textwidth}
  }
    \toprule
    \multirow{2}{*}{Test Set} & \multirow{2}{*}{Method}
      & \multicolumn{3}{c}{Recall} & \multicolumn{3}{c}{Precision}
      & \multicolumn{3}{c}{F1} & \multicolumn{3}{c}{nDCG}
      & \multirow{2}{*}{MRR} \\
    \cmidrule(lr){3-5}\cmidrule(lr){6-8}\cmidrule(lr){9-11}\cmidrule(lr){12-14}
    & & @1 & @5 & @10 & @1 & @5 & @10 & @1 & @5 & @10 & @1 & @5 & @10 & \\
    \midrule
    \multirow{7}{*}{Test-A}
      & Lean Search       & 2.0 & 4.0 & 4.0 & 2.0 & 0.8 & 0.4 & 2.0 & 1.3 & 0.7 & 2.0 & 3.1 & 3.1 & 2.9 \\
      & Moogle            & 6.0 & 10.0 & 10.0 & 6.0 & 2.0 & 1.0 & 6.0 & 3.3 & 1.8 & 6.0 & 8.3 & 8.3 & 7.8 \\
      & Lean Explore      & 16.0 & 37.0 & 50.0 & 16.0 & 7.4 & 5.0 & 16.0 & 12.3 & 9.1 & 16.0 & 26.7 & 30.9 & 26.5 \\
      & Lean State Search & 12.0 & 18.0 & 24.0 & 12.0 & 3.6 & 2.4 & 12.0 & 6.0 & 4.4 & 12.0 & 14.9 & 16.8 & 15.1 \\
      & LeanPremise & 3.0 & 7.0 & 10.0 & 3.0 & 1.4 & 1.0 & 3.0 & 2.3 & 1.8 & 3.0 & 5.3 & 6.2 & 5.8 \\
      & Tree-based Search & 82.0 & 84.0 & 86.0 & 82.0 & 16.8 & 8.6 & 82.0 & 28.0 & 15.6 & 82.0 & 83.1 & 83.7 & 83.3 \\
      \cmidrule(lr){2-15}
      & \textbf{R-DGCN system}
        & \textbf{94.0} & \textbf{99.0} & \textbf{99.0}
        & \textbf{94.0} & \textbf{19.8} & \textbf{9.9}
        & \textbf{94.0} & \textbf{33.0} & \textbf{18.0}
        & \textbf{94.0} & \textbf{96.6} & \textbf{96.6}
        & \textbf{95.9} \\
    \midrule
    \multirow{7}{*}{Test-B}
      & Lean Search       & 14.6 & 25.2 & 28.0 & 14.6 & 5.0 & 2.8 & 14.6 & 8.4 & 5.1 & 14.6 & 20.4 & 21.3 & 19.2 \\
      & Moogle            & 6.4 & 13.4 & 16.3 & 6.4 & 2.7 & 1.6 & 6.4 & 4.5 & 3.0 & 6.4 & 10.1 & 11.1 & 9.6 \\
      & Lean Explore      & 9.2 & 17.2 & 20.8 & 9.2 & 3.4 & 2.1 & 9.2 & 5.7 & 3.8 & 9.2 & 13.4 & 14.5 & 13.0 \\
      & Lean State Search & 8.7 & 17.9 & 22.0 & 8.7 & 3.6 & 2.2 & 8.7 & 6.0 & 4.0 & 8.7 & 13.5 & 14.8 & 13.0 \\
      & LeanPremise & 6.1 & 13.2 & 17.3 & 6.1 & 2.6 & 1.7 & 6.1 & 4.4 & 3.1 & 6.1 & 9.8 & 11.1 & 9.9 \\
      & Tree-based Search & 25.8 & 28.0 & 28.7 & 25.8 & 5.6 & 2.9 & 25.8 & 9.4 & 5.2 & 25.8 & 27.0 & 27.2 & 26.9 \\
      \cmidrule(lr){2-15}
      & \textbf{R-DGCN system}
        & \textbf{29.5} & \textbf{41.8} & \textbf{64.4}
        & \textbf{29.5} & \textbf{8.4} & \textbf{6.4}
        & \textbf{29.5} & \textbf{13.9} & \textbf{11.7}
        & \textbf{29.5} & \textbf{35.9} & \textbf{43.4}
        & \textbf{37.9} \\
    \midrule
    \multirow{7}{*}{Test-C}
      & Lean Search       & 7.2 & 18.2 & 24.1 & 7.2 & 3.6 & 2.4 & 7.2 & 6.1 & 4.4 & 7.2 & 12.9 & 14.8 & 12.5 \\
      & Moogle            & 4.6 & 12.0 & 15.5 & 4.6 & 2.4 & 1.6 & 4.6 & 4.0 & 2.8 & 4.6 & 8.4 & 9.5 & 8.0 \\
      & Lean Explore      & 6.4 & 15.7 & 21.0 & 6.4 & 3.1 & 2.1 & 6.4 & 5.2 & 3.8 & 6.4 & 11.2 & 12.9 & 11.1 \\
      & Lean State Search & 7.6 & 18.3 & 24.7 & 7.6 & 3.7 & 2.5 & 7.6 & 6.1 & 4.5 & 7.6 & 13.1 & 15.2 & 13.1 \\
      & LeanPremise & 2.6 & 6.3 & 8.6 & 2.6 & 1.3 & 0.9 & 2.6 & 2.1 & 1.6 & 2.6 & 4.5 & 5.2 & 4.6 \\
      & Tree-based Search
        & 18.6 & 26.5 & 31.4
        & 18.6 & 5.3 & 3.1
        & 18.6 & 8.8 & 5.7
        & 18.6 & 22.7 & 24.3
        & 23.2 \\
      \cmidrule(lr){2-15}
      & \textbf{R-DGCN system}
        & \textbf{19.0} & \textbf{34.2} & \textbf{42.1}
        & \textbf{19.0} & \textbf{6.8} & \textbf{4.2}
        & \textbf{19.0} & \textbf{11.4} & \textbf{7.6}
        & \textbf{19.0} & \textbf{27.0} & \textbf{29.5}
        & \textbf{26.9} \\
    \bottomrule
  \end{tabular}
  
\end{table}

R-DGCN records higher recall and MRR across the three query sets in this
tool-level reference comparison under each tool's stated evaluation rules
(Table~\ref{tab:main_results}). On Test-A, it reaches 94\% R@1 and 99\% R@5,
compared with 82\% and 84\% for Tree-based Search, placing the recorded premise
first for most queries. The largest R@10 gain appears on Test-B, where recall
increases from 28.7\% to 64.4\%, a difference of 35.7 percentage points.
On Test-C, R@10 rises from 31.4\% to 42.1\%, extending the retrieval advantage
to the rewrite-oriented query set. Higher MRR on both sets also indicates
improved placement of recorded premises. The larger recall gains at @10 on Test-B and Test-C are consistent with
combining learned relevance and explicit structural coverage. Constructor-field
relations distinguish operator, argument, binder-type, and body positions,
while reverse edges supply the surrounding expression context. Training on
theorem-use pairs lets the encoder associate these role-sensitive patterns
with premise relevance. CM then measures how much of a candidate theorem's
weighted structure is covered by the query, adding an explicit matching signal
to the learned similarity. These two views provide complementary ranking cues
when a theorem shares structure with part of a larger goal, as can occur in
rewrite queries.
The controlled comparisons below examine the encoder and fusion scores on Test-B.

\subsection{Retrieval Efficiency Results}
\label{sec:exp_efficiency}

\paragraph{Retrieval latency.}
\label{sec:latency_protocol}
Table~\ref{tab:latency_online} examines the cost of returning a ranked premise
list during proof search with precomputed theorem embeddings.
For Test-B, R-DGCN computes exact dense cosine scores against the precomputed
theorem-embedding matrix, and the complete system reranks the semantic
top-2,000 with CM.
R-DGCN-only returns the cosine ranking without CM. The same R-DGCN candidate
protocol is used in the retrieval-quality and latency evaluations.
Tree-based Search and both R-DGCN variants are measured on the same hardware
with the same per-query timer boundaries, from query processing to the final
ranked premise list.
Appendix~\ref{sec:appendix_latency} specifies the timing configuration.

\begin{table}[ht]
\caption{Test-B retrieval latency (seconds/query). P50--P95 are percentiles and
$\Delta=\mathrm{P95}-\mathrm{P50}$.}
  \label{tab:latency_online}
  \centering
  \footnotesize
  \setlength{\tabcolsep}{3.2pt}
  \renewcommand{\arraystretch}{1.08}
  \begin{tabular}{l*{6}{c}}
    \toprule
    Method & P50 & P75 & P90 & P95 & Mean & $\Delta$ \\
    \midrule
    Tree-based Search & 79.44 & 102.29 & 206.76 & 268.44 & 91.54 & 189.00 \\
    \midrule
    \textbf{R-DGCN-only} & \textbf{0.019} & \textbf{0.020} & \textbf{0.021} & \textbf{0.023} & \textbf{0.020} & \textbf{0.0047} \\
    \textbf{R-DGCN system} & \textbf{0.39} & \textbf{1.00} & \textbf{1.96} & \textbf{2.80} & \textbf{0.79} & \textbf{2.40} \\
    \bottomrule
  \end{tabular}
  
\end{table}

The R-DGCN system reduces median latency from 79.44 to 0.39 seconds relative
to Tree-based Search, a roughly $200\times$ speedup. P95 latency falls from
268.44 to 2.80 seconds, showing that the speed advantage extends to slower
queries. R-DGCN-only returns a ranking in 19 milliseconds at the median and
23 milliseconds at P95, with little variation between these percentiles.

The pipeline amortizes theorem encoding across queries by storing theorem
embeddings offline. Each online query is encoded once, and library-wide
similarity scores are computed against the cached embedding matrix. This
organization places the broad candidate search in dense vector scoring and
reserves tree matching for the semantic top-2,000. CM therefore adds explicit
structural coverage on a fixed-size shortlist, while the encoder handles
retrieval across the library. The complete system maintains a mean latency of
0.79 seconds with this reranking stage, combining structural refinement with
subsecond average retrieval time.

\subsection{Ablation Studies}
\label{sec:exp_quality}

The Test-B ablations examine the choice of expression representation and the
contributions of score fusion, graph structure, and preprocessing.

\paragraph{Encoder and shortlist-scoring comparisons.}
Table~\ref{tab:controlled_references} examines whether encoding Lean's
constructor-field relationships improves premise ranking relative to a
relation-agnostic tree encoder and textual or sequential encoders. The trained Transformer tests sequence encoding as
an alternative to graph message passing. The fusion rows test whether adding
CM to trained encoder scores improves ranking. The structural fingerprint
separately rescores the fixed R-DGCN top-2,000 shortlist.
Appendix~\ref{sec:appendix_reference_encoders} gives the candidate and scoring
settings for each representation.

\begin{table}[htbp]
  \caption{Encoder and shortlist-scoring comparisons on Test-B (\%).}
  \label{tab:controlled_references}
  \centering
  \small
  \setlength{\tabcolsep}{5.0pt}
  \renewcommand{\arraystretch}{1.05}
  \begin{tabular}{lcccc}
    \toprule
    Encoder / representation & R@1 & R@5 & R@10 & MRR \\
    \midrule
    \multicolumn{5}{l}{\emph{Standalone encoder comparisons}} \\
    Relation-agnostic tree encoder & 8.09 & 26.75 & 27.33 & 17.47 \\
    Frozen sentence encoder (Lean strings) & 10.53 & 17.87 & 21.79 & 14.36 \\
    Capacity-matched Transformer & 13.02 & 19.68 & 23.75 & 17.32 \\
    \textbf{R-DGCN-only} & \textbf{20.95} & \textbf{28.05} & \textbf{47.58} & \textbf{26.92} \\
    \addlinespace
    \multicolumn{5}{l}{\emph{Shortlist rescoring and fusion}} \\
    Capacity-matched Transformer + CM & 17.15 & 25.85 & 30.10 & 21.80 \\
    Structural fingerprint & 14.12 & 21.02 & 42.04 & 19.47 \\
    Structural fingerprint + CM & 13.02 & 19.45 & 41.24 & 18.19 \\
    \textbf{R-DGCN system} & \textbf{29.51} & \textbf{41.84} & \textbf{64.40} & \textbf{37.91} \\
    \bottomrule
  \end{tabular}
  
\end{table}

R-DGCN-only leads the standalone encoders on all four metrics, with R@1 of
20.95\% compared with 13.02\% for the trained Transformer. Its relation-specific
message passing directly aggregates operator--argument and binder--body
structure, providing a structural bias for premise ranking. CM complements
learned similarity with explicit weighted tree coverage, raising R-DGCN's
R@10 from 47.58\% to 64.40\% and the Transformer's from 23.75\% to 30.10\%.
These gains indicate that structural coverage refines rankings from different
learned representations. The fingerprint rows separately assess handcrafted
structural rescoring on the fixed R-DGCN top-2,000 shortlist.

\paragraph{System and encoder ablation.}
Table~\ref{tab:query_sensitivity} examines three design choices. The component
comparison tests the benefit of combining learned similarity and weighted
directional coverage and CM reranking shares the complete system's embedding
shortlist. The structural controls compare the complete relation schema with
two coarser encodings: directed untyped GCN merges constructor-field roles,
whereas role-only undirected GCN merges forward and reverse relation channels.
The preprocessing comparison tests the full pipeline against binder-only, wrapper-only, and arithmetic-only
variants. All preprocessing variants use the same CSE pass and
encoder-only cosine ranking. Appendix~\ref{sec:appendix_structural_controls}
defines the structural controls and their training settings.

\begin{table}[H]
  \caption{System, encoder, and preprocessing ablation on Test-B (\%).}
  \label{tab:query_sensitivity}
  \centering
  \footnotesize
  \setlength{\tabcolsep}{3.5pt}
  \renewcommand{\arraystretch}{1.06}
  \begin{tabular}{lcccc}
    \toprule
    System condition & R@1 & R@5 & R@10 & MRR \\
    \midrule
    \multicolumn{5}{l}{\emph{Component deletion}} \\
    \textbf{R-DGCN system}
      & \textbf{29.51} & \textbf{41.84} & \textbf{64.40} & \textbf{37.91} \\
    R-DGCN-only & 20.95 & 28.05 & 47.58 & 26.92 \\
    CM reranking & 23.53 & 40.24 & 42.69 & 32.07 \\
    \addlinespace
    \multicolumn{5}{l}{\emph{Structural encoder controls}} \\
    \textbf{R-DGCN-only}
      & \textbf{20.95} & \textbf{28.05} & \textbf{47.58} & \textbf{26.92} \\
    Directed untyped GCN & 15.65 & 22.20 & 42.99 & 21.68 \\
    Role-only undirected GCN & 2.24 & 23.38 & 27.70 & 9.40 \\
    \addlinespace
    \multicolumn{5}{l}{\emph{Preprocessing training ablations}} \\
    \textbf{R-DGCN-only (full preprocessing)}
      & \textbf{20.95} & \textbf{28.05} & \textbf{47.58} & \textbf{26.92} \\
    Raw + binder simplification & 11.16 & 18.43 & 25.80 & 16.15 \\
    Raw + wrapper stripping & 11.99 & 19.53 & 26.79 & 17.05 \\
    Raw + arithmetic normalization & 12.45 & 19.89 & 27.34 & 17.54 \\
   \bottomrule
  \end{tabular}
  
\end{table}

The fused score achieves 64.40\% R@10, exceeding R-DGCN-only by 16.82 percentage
points and CM reranking by 21.71 points. The two scores have complementary
ranking strengths: CM reranking places more recorded premises in the top one
and top five, while R-DGCN-only retrieves more within the top ten. Their
combination improves all four metrics over either score alone, supporting
fusion of learned similarity with weighted directional coverage on the shared
shortlist. The complete role-and-direction configuration leads both tested
structural controls on all four metrics. Its R@10 is 47.58\%, versus 42.99\%
for directed untyped GCN and 27.70\% for role-only undirected GCN.
For preprocessing, the full pipeline reaches 47.58\% R@10, compared with
25.80\% for binder simplification and 26.79\% for wrapper stripping.
Its advantage across all four metrics supports combining the preprocessing
rules when learning from Lean expressions.

\paragraph{Variation across seed checkpoints.}
To examine whether fusion gains persist across training runs,
Table~\ref{tab:seed_summary} compares five matched encoder-only and fused
runs on Test-B. These include seed 42, used for the component comparisons
in Table~\ref{tab:query_sensitivity}.

\begin{table}[H]
  \caption{Test-B results across five seeds (mean $\pm$ standard deviation, \%).}
  \label{tab:seed_summary}
  \centering
  \footnotesize
  \setlength{\tabcolsep}{4pt}
  \renewcommand{\arraystretch}{1.08}
  \begin{tabular}{lcccc}
    \toprule
    Method & R@1 & R@5 & R@10 & MRR \\
    \midrule
    R-DGCN-only & $19.57\pm1.11$ & $26.57\pm1.14$ & $46.78\pm1.02$ & $25.58\pm1.07$ \\
    R-DGCN system & $28.19\pm4.27$ & $38.79\pm4.14$ & $60.73\pm3.72$ & $35.96\pm4.06$ \\
    \bottomrule
  \end{tabular}
  
\end{table}

Fusion raises mean R@10 from 46.78\% to 60.73\%, a gain of 13.95 percentage
points, and improves all four metrics in every matched run. The benefit of
combining learned similarity with structural coverage therefore recurs across
separately trained encoders. Appendix~\ref{sec:appendix_seed_sensitivity}
gives the per-seed results.

\section{Conclusion}
\label{sec:conclusion}

We introduce a Lean premise retrieval system built around a role-sensitive
structural representation and a scoring pipeline that combines Lean-specific
canonicalization and common-subexpression compression, directed
multi-relational graphs preserving constructor-field roles, an R-DGCN
encoder that maps queries and theorems into a shared embedding space, and embedding search with directed CM reranking.
The tool-level results report R-DGCN retrieval coverage across the three
benchmarks, while the controlled Test-B comparisons show gains from score
fusion. In the latency benchmark, the complete system uses precomputed theorem
embeddings and achieves a median latency of 0.39 seconds, with lower median
and tail retrieval times than Tree-based Search.
The ablations support the complementary use of learned similarity and explicit
structural coverage for premise ranking.

\section*{AI Use Statement}
Generative AI tools were used to assist with language editing, LaTeX and document
formatting, and the preparation of scientific figures. They were not used to
formulate the research hypotheses, develop the proposed methodology, derive
mathematical claims or proofs, design the experiments, or generate or clean the
experimental data. All AI-assisted text, code, and figures were reviewed and,
where applicable, tested or independently verified by the authors, who take full
responsibility for the final content and claims.


\bibliography{references}
\bibliographystyle{plainnat}

%%%%%%%%%%%%%%%%%%%%%%%%%%%%%%%%%%%%%%%%%%%%%%%%%%%%%%%%%%%%%%%%%%%%%%%%%%%%%%%
%%%%%%%%%%%%%%%%%%%%%%%%%%%%%%%%%%%%%%%%%%%%%%%%%%%%%%%%%%%%%%%%%%%%%%%%%%%%%%%
% APPENDIX
%%%%%%%%%%%%%%%%%%%%%%%%%%%%%%%%%%%%%%%%%%%%%%%%%%%%%%%%%%%%%%%%%%%%%%%%%%%%%%%
%%%%%%%%%%%%%%%%%%%%%%%%%%%%%%%%%%%%%%%%%%%%%%%%%%%%%%%%%%%%%%%%%%%%%%%%%%%%%%%
\clearpage
\appendix

\section{Data and Split Details}
\label{sec:appendix_data}

\subsection{Theorem library and database schema}
\label{sec:appendix_data_library}

Controlled runs use one fixed Mathlib4 v4.27.0-rc1 library of
$N=218{,}415$ kernel-checked theorems, identified by fully qualified names and
serialized for retrieval.

Theorem entries are stored in a PostgreSQL table \texttt{mathlib\_filtered}.
Table~\ref{tab:db_schema} summarizes its schema. Each row corresponds to one theorem entry and contains
both raw and preprocessed representations. In particular, \texttt{expr\_json} stores the elaborated
Lean kernel expression, while \texttt{expr\_cse\_json} stores the canonicalized expression after
common subexpression elimination (CSE). Structural statistics are stored in
dedicated columns: \texttt{node\_count}, \texttt{tree\_depth}, and
\texttt{simp\_node\_count}. The \texttt{hetero\_graph\_json} column stores the
materialized role-aware directed multi-relational graph used for offline
theorem encoding.

\begin{table}[htbp]
  \caption{Schema of the \texttt{mathlib\_filtered} table used for premise retrieval.}
  \label{tab:db_schema}
  \vskip 0.06in
  \centering
  \small
  \setlength{\tabcolsep}{4.5pt}
  \renewcommand{\arraystretch}{1.08}
  \begin{tabular}{lll}
    \toprule
    Column name & Data type & Description \\
    \midrule
    \texttt{id}
      & \texttt{integer}
      & Unique identifier of the theorem entry. \\
    \texttt{name}
      & \texttt{varchar}
      & Fully qualified Lean constant name. \\
    \texttt{statement\_str}
      & \texttt{text}
      & Pretty-printed statement (inspection/debugging only). \\
    \texttt{expr\_json}
      & \texttt{jsonb}
      & Serialized elaborated Lean expression. \\
    \texttt{expr\_cse\_json}
      & \texttt{jsonb}
      & Canonicalized expression after CSE (offline). \\
    \texttt{node\_count}
      & \texttt{integer}
      & Node count after canonicalization and CSE. \\
    \texttt{tree\_depth}
      & \texttt{integer}
      & Max depth of the canonicalized expression tree. \\
    \texttt{simp\_node\_count}
      & \texttt{integer}
      & Node count after lightweight syntactic simplifications. \\
    \texttt{hetero\_graph\_json}
      & \texttt{jsonb}
      & Serializable role-aware directed multi-relational graph. \\
    \bottomrule
  \end{tabular}
  
\end{table}

\subsection{Offline preprocessing and cached artifacts}
\label{sec:appendix_data_preprocess}

Theorem expressions are processed offline by the canonicalization--CSE--graph
pipeline (Sections~\ref{sec:canon_graph_canon}--\ref{sec:canon_graph_graph}).
Node statistics are stored in dedicated columns of \texttt{mathlib\_filtered},
while the materialized graph is stored in \texttt{hetero\_graph\_json}.
Offline theorem encoding loads the graph payload without repeating symbolic
graph construction; online retrieval reuses the resulting embedding matrix.

\paragraph{Serializable heterograph format.}
Each entry in \texttt{hetero\_graph\_json} is a JSON object of the form
\[
\texttt{hetero\_graph\_json}
=
\{\;
\texttt{"x"}:[x_0,\dots,x_{n-1}],\;
\texttt{"edges"}:\{\texttt{rel}\mapsto [[s,t],\dots]\}
\;\},
\]
where \texttt{x} is a list of integer node labels and
\texttt{edges} is a dictionary mapping each relation name from a fixed,
predefined relation inventory to a list of directed edges.

Concretely, the list \texttt{x} has length $n$ and stores, for each node in the
canonicalized expression graph, the integer index of its normalized node label
in the shared vocabulary $\mathcal{V}$.
Serialization maps out-of-vocabulary or malformed labels to a dedicated
\texttt{<UNK>} index, so stored node indices are valid.

For each relation \texttt{rel}, the value \texttt{edges[rel]} is a list of pairs
\texttt{[src, dst]}, where \texttt{src} and \texttt{dst} are integer indices into
\texttt{x}.
Edges are directed and typed: each relation corresponds to a constructor-field
role in the Lean expression AST (e.g., \texttt{app\_fn}, \texttt{app\_arg},
\texttt{forall\_body}), and every relation is paired with an explicit reverse
relation to enable direction-sensitive message passing.
If a relation is not present in the in-memory graph, it is still included in the
JSON payload with an empty edge list, ensuring a fixed and predictable schema.

The following schematic canonicalized expression tree illustrates the storage
format.
After canonicalization and CSE, the serialized expression remains a rooted
syntax tree whose internal nodes are constructors and whose leaves are
constants, literals, or variables, including CSE placeholders. Each occurrence
has its own node; repeated placeholders do not point to a shared subtree.
CM operates on this tree, while the GNN graph adds typed forward and reverse
edges between its node occurrences.

\begin{center}
\begin{minipage}{0.94\linewidth}
\vspace{0.5ex}
\centering
\[
\begin{array}{l}
\texttt{ForallE} \\
\quad\texttt{binderType} \rightarrow \texttt{Const(\dots)} \\
\quad\texttt{body} \rightarrow \texttt{App} \\
\qquad\texttt{app\_fn} \rightarrow \texttt{Const(\dots)} \\
\qquad\texttt{app\_arg} \rightarrow \texttt{App} \\
\qquad\qquad\texttt{app\_fn} \rightarrow \texttt{Const(\dots)} \\
\qquad\qquad\texttt{app\_arg} \rightarrow \texttt{Var}
\end{array}
\]
\end{minipage}
\end{center}

Applications use Lean's native left-associated binary constructor: a multi-argument
application is represented as nested \texttt{App} nodes, with one
\texttt{app\_fn} and one \texttt{app\_arg} field at each node. This view
assigns each child its constructor-field role, such as
\texttt{binderType}, \texttt{body}, \texttt{app\_fn}, or \texttt{app\_arg}.
These roles are preserved explicitly in the graph representation.

\paragraph{Node list (\texttt{x}).}
After node-label normalization, every node in the canonicalized tree is assigned
a discrete vocabulary index.
The ordered node list
\(\texttt{x} = [x_0, x_1, \dots, x_{n-1}]\)
stores these indices, where each $x_i$ corresponds to the normalized label of
the $i$-th node with a constructor type plus a normalized payload.
Out-of-vocabulary labels are mapped to a dedicated \texttt{<UNK>} index.

\paragraph{Typed directed edges.}
Typed edges derived from constructor--field roles are stored explicitly in the
\texttt{edges} dictionary.
Each key corresponds to one relation in the fixed relation inventory used by the
graph encoder, and the associated value is a list of directed source--target
index pairs \texttt{[src, dst]}, where \texttt{src} and \texttt{dst} index into
\texttt{x}.
Forward relations encode child-to-parent links (e.g.,
\texttt{forall\_binderType}, \texttt{forall\_body}, \texttt{app\_fn},
\texttt{app\_arg}), and each forward relation is paired with an explicit reverse
relation (e.g., \texttt{forall\_body\_rev}, \texttt{app\_arg\_rev}) to support
direction-sensitive propagation. A schematic JSON payload stored in the database thus has the form:
\begin{center}
\begin{minipage}{0.94\linewidth}

\centering
\ttfamily\small
\begin{tabular}{@{}l@{}}
\{ \\
\quad "x": [x0, x1, \dots, x(n-1)], \\
\quad "edges": \{ \\
\qquad "forall\_binderType": [[s, t], \dots], \\
\qquad "forall\_body": [[s, t], \dots], \\
\qquad "app\_fn": [[s, t], \dots], \\
\qquad "app\_arg": [[s, t], \dots], \\
\qquad "app\_arg\_rev": [[t, s], \dots], \\
\qquad "forall\_body\_rev": [[t, s], \dots], \\
\qquad \dots \\
\quad \} \\
\}
\end{tabular}

\end{minipage}
\end{center}

All relations in the inventory appear as keys in the dictionary, even if the
corresponding edge list is empty.
This design enforces a fixed and predictable schema for graph serialization and
simplifies reconstruction of role-aware heterographs at load time.

\paragraph{Robustness and minimal payloads.}
Serialization enforces the conditions required by the strict deserializer used
at retrieval time.
Empty node lists are replaced with a single \texttt{<UNK>} node, edges with
out-of-range endpoints are removed, and malformed graphs fall back to a minimal
payload containing one node and empty edge lists for all relations.

\subsection{Training supervision}
\label{sec:appendix_training_data}

The training supervision is extracted from Lean4's Mathlib4 version
v4.27.0-rc1, focusing on theorem proofs containing explicit theorem-linked
tactic evidence. In particular, we mine supervision from \texttt{rw}-style
tactic steps, where the proof state immediately before tactic execution can be
paired with the theorem used by that step.

Each raw supervision unit is a source row from the tactic trace and an applied
theorem. The row's parent declaration is recorded as \texttt{declName}, its
source row identifier is the query record identifier, and its serialized
goal/query expression is stored in \texttt{mainGoalTypeJson}. For exact-based
records, the explicit-argument types extracted from the elaborated item are
stored separately as evaluation metadata and are not appended to the query
expression. The query-side expression is canonicalized and passed to graph
construction. The applied theorem name \texttt{appFnName} is the positive
premise identifier; its expression is looked up separately in
\texttt{mathlib\_filtered.expr\_cse\_json}. Thus the query expression is a
trace-derived query artifact, whereas the premise expression is a
theorem-library artifact.

We exclude trivial \texttt{rfl}-style steps and malformed or unavailable theorem
references. The remaining valid positive
pairs are stored as the main supervision set \texttt{train\_premise\_pos}. We
also construct an augmented set \texttt{train\_perturb\_pos} by applying
lightweight syntactic perturbations to the query side while retaining the same
premise label.

The final R-DGCN checkpoint and the capacity-matched role-sequence
Transformer use 44,000 supervision pairs: 40,000 original pairs from
\texttt{train\_premise\_pos} and 4,000 syntactically perturbed pairs from
\texttt{train\_perturb\_pos}. Perturbation is enabled with a mixing cap
$r=0.10$; the selected perturbations constitute approximately $9.09\%$ of
this pool. The mixed pool is split into 39,600 training and 4,400 validation
records, as detailed in Appendix~\ref{sec:appendix_train_data}.

\subsection{Evaluation datasets}
\label{sec:appendix_data_tests}

We evaluate two Tree-based Search-derived Lean4 premise-selection test sets,
Test-A and Test-B~\citep{wang2025treebasedlean4}, together with Test-C, a test
set constructed by our extraction pipeline. An evaluation unit is one retained
query record, identified by the fully qualified name of its parent declaration
(the query declaration name). Deduplication uses this query-side name.
The applied premise identifier is the record's label and is not part of the
deduplication key. Each retained evaluation record has one recorded premise.

\textbf{Test-A} contains $100$ deduplicated query records and serves as a
diagnostic dataset. Lean 4.27.0-rc1 elaborates 99 statements; one record has an
unmatched closing delimiter and is retained as an explicit parse failure in the
fixed denominator.
\textbf{Test-B} contains $6{,}104$ queries and is used as the primary benchmark for
quantitative evaluation.
Both datasets are derived from \citet{wang2025treebasedlean4}.
We updated Test-B for Lean/Mathlib v4.27.0-rc1 by removing unavailable legacy
theorems. Test-B retains the Tree-based Search extraction metadata: the
instrumented \texttt{exact} step is elaborated and the inferred types of its
explicit arguments are recorded as an evaluation-side field. These types are
used only to check the recalled premise; they are not appended to the benchmark
query or supplied to the encoder. The ranked query is formed from the target
and local context captured before tactic execution, after reverting the locals.

\textbf{Test-C} is constructed by our own extraction pipeline from Lean tactic
traces and contains a broader, more heterogeneous query distribution.
In contrast to Test-B, which consists exclusively of theorem commands,
Test-C focuses on rewrite-style proof steps (e.g., \texttt{rw}-style rewriting)
and includes queries arising from multiple command categories.

Specifically, Test-C contains $12{,}494$ queries spanning \texttt{theorem},
\texttt{instance}, \texttt{abbrev}, \texttt{example}, and \texttt{structure}
commands.
It contains a wider range of expression sizes, binder structures, and
typeclass-related artifacts than the theorem-only Test-B setting, with queries
from multiple command categories and proof-state forms.

Table~\ref{tab:testc_syntaxkind} reports the distribution of
\texttt{commandSyntaxKind} in Test-C, highlighting the dominance of
rewrite-related queries originating from \texttt{theorem} and \texttt{instance}
commands, while also including less frequent but structurally distinct forms
such as \texttt{abbrev} and \texttt{example}.

The reported Test-A, Test-B, and Test-C sizes count retained query records
after deduplication by query declaration name.

\begin{table}[htbp] \caption{Distribution of \texttt{commandSyntaxKind} in Test-C (ours).} \label{tab:testc_syntaxkind} \vskip 0.06in \centering \small \setlength{\tabcolsep}{5.2pt} \renewcommand{\arraystretch}{1.05} \begin{tabular}{lr} \toprule \texttt{commandSyntaxKind} & Count \\ \midrule \texttt{theorem} & 6{,}247 \\ \texttt{instance} & 5{,}404 \\ \texttt{abbrev} & 806 \\ \texttt{example} & 29 \\ \texttt{structure} & 8 \\ \bottomrule \end{tabular}  \end{table}

\paragraph{Failure accounting.}
Input and execution failures remain in the fixed denominator, including the
single Test-A delimiter failure. External reference tools use their reported
configurations.

\subsection{Precomputed embedding matrix and consistency checks}
\label{sec:appendix_index_audit}

\texttt{IndexBuilder} generates and loads the theorem-embedding sidecar. The
sidecar aligns each theorem's identifier, qualified name, canonicalized+CSE
expression, and CM tree with its 64-dimensional embedding. The complete
218,415-row float32 matrix occupies approximately 56~MB. The matrix rows and
identifier array follow the same frozen theorem order. At initialization, rows
are $L_2$-normalized and the matrix is loaded for exact dense cosine scoring.
The checkpoint, preprocessing configuration, and theorem order identify the
embedding-cache version used for evaluation.

A separate two-query, three-theorem consistency check compares direct online
encoding with sidecar lookup. It preserves the complete order and tie-break,
with maximum absolute errors of $5.96\times10^{-8}$ for embeddings and cosine
scores and $2.09\times10^{-8}$ for the fused score. A direct three-row probe of
the full sidecar against the evaluated checkpoint gives a maximum embedding
deviation of $1.04\times10^{-7}$.

\subsection{Latency measurement details}
\label{sec:appendix_latency}

The R-DGCN latency benchmark uses the semantic retrieval protocol in
Appendix~\ref{sec:appendix_retrieval_semantic}: cosine scores are computed
against the precomputed theorem-embedding matrix, filtered to state-visible
non-parent declarations,
and sorted before the semantic top-2,000 are selected for CM reranking.
R-DGCN-only returns the filtered cosine ranking without CM.

All methods in Table~\ref{tab:latency_online} are measured on the same NVIDIA
A10 (23~GB) and Intel Xeon Platinum 8369B host (16 logical CPUs). For each
method, timing starts with per-query processing and ends when the final ranked
premise list is produced; one-time initialization is excluded. The R-DGCN
dense-scoring benchmark covers all 6,104 Test-B queries in frozen order across
three sequential shards, with zero failed rows. Each shard loads the sidecar
once; offline embedding computation, sidecar loading, and initial device transfer
are outside the per-query timings. Query processing, candidate construction,
encoding or lookup, cosine scoring, CM reranking where applicable, and final
sorting are included in the online timings. Under this configuration,
R-DGCN-only has a median latency of 0.019 seconds, a P95 of 0.023 seconds,
and a mean of 0.020 seconds. The complete system has a median of 0.39 seconds,
a P95 of 2.80 seconds, and a mean of 0.792945 seconds, including CM reranking.

\subsection{LeanPremise target eligibility}
\label{sec:appendix_leanpremise_blacklist}

For the LeanPremise rows in Table~\ref{tab:main_results}, Test-B and
Test-C omit targets listed in LeanHammer's official blacklist, and a
semantically consistent theorem name is counted as a hit. These rows follow
LeanPremise's native target eligibility and hit criterion and are tool-level
references with a different eligible query population.

\subsection{Metric definitions}
\label{sec:appendix_metrics}

Encoder comparisons report Recall@$k$. Each query $q$ is an evaluation unit
as defined in Appendix~\ref{sec:appendix_data_tests}. Let $\mathcal{D}^{\mathrm{vis}}_q$ be the theorem declarations visible in
the proof state after excluding the parent declaration. The ranked list
$\mathcal{L}_q$ is obtained by sorting the cosine or fused scores restricted to
$\mathcal{D}^{\mathrm{vis}}_q$; visibility filtering therefore precedes every
reported rank. Let
$r_q^{\mathrm{pos}}$ be the rank of the recorded theorem-use label in that
list, or infinity when absent. Failed inputs or runs contribute zero under the
fixed denominator. Define
$h^{\mathrm{pos}}_{q,k}=\mathbf{1}[r_q^{\mathrm{pos}}\leq k]$.

For $N$ queries, metrics are macro-averaged; table entries are these averages
multiplied by $100$:
\begin{align*}
\mathrm{Recall@}k
&= \frac{1}{N}\sum_{q=1}^{N} h^{\mathrm{pos}}_{q,k},
&
\mathrm{Precision@}k
&= \frac{1}{N}\sum_{q=1}^{N}\frac{h^{\mathrm{pos}}_{q,k}}{k},\\
\mathrm{F1@}k
&= \frac{1}{N}\sum_{q=1}^{N}
\frac{2p_{q,k}\,\mathrm{rec}_{q,k}}{p_{q,k}+\mathrm{rec}_{q,k}},
&
\mathrm{nDCG@}k
&= \frac{1}{N}\sum_{q:1\leq r_q^{\mathrm{pos}}\leq k}
\frac{1}{\log_2(r_q^{\mathrm{pos}}+1)},\\
\mathrm{MRR}
&= \frac{1}{N}\sum_{q:r_q^{\mathrm{pos}}<\infty}
\frac{1}{r_q^{\mathrm{pos}}},
\end{align*}
where $p_{q,k}=h^{\mathrm{pos}}_{q,k}/k$ and
$\mathrm{rec}_{q,k}=h^{\mathrm{pos}}_{q,k}$ are the per-query
precision and recall, respectively; the F1 term is defined as zero when both
are zero. With one recorded premise per query, Precision@$k$ and F1@$k$ are
deterministic functions of Recall@$k$; they are included for compatibility with
the tool-level table. The ideal DCG is one.

\section{Canonicalization Details}
\label{sec:appendix_canon}

This appendix provides implementation-level details of the canonicalization
pipeline summarized in Section~\ref{sec:canon_graph_canon}.
The pipeline constructs the syntactic representation used by the graph encoder
and CM. Source expressions remain available separately for Lean checking and
evaluation.

\subsection{Canonicalization pipeline and fixed parameters}

Canonicalization is implemented as a fixed, recursive rewrite sequence that is
applied uniformly to all expressions appearing in training supervision,
evaluation queries, and the theorem library.
Given an input expression $e$, the pipeline produces a canonicalized expression
$\tilde e$ via
\[
\tilde e
=
\mathcal{N}_{\mathrm{arith}}
\bigl(
\mathcal{N}_{\mathrm{wrap}}
(
\mathcal{N}_{\mathrm{bind}}(e)
)
\bigr),
\]
where binder simplification, typeclass wrapper stripping, and arithmetic
normalization are applied in this order.
After canonicalization, a standard common subexpression elimination (CSE) pass
is applied before downstream processing.

\begin{figure}[htbp]
  \centering
  \includegraphics[width=0.9\linewidth]{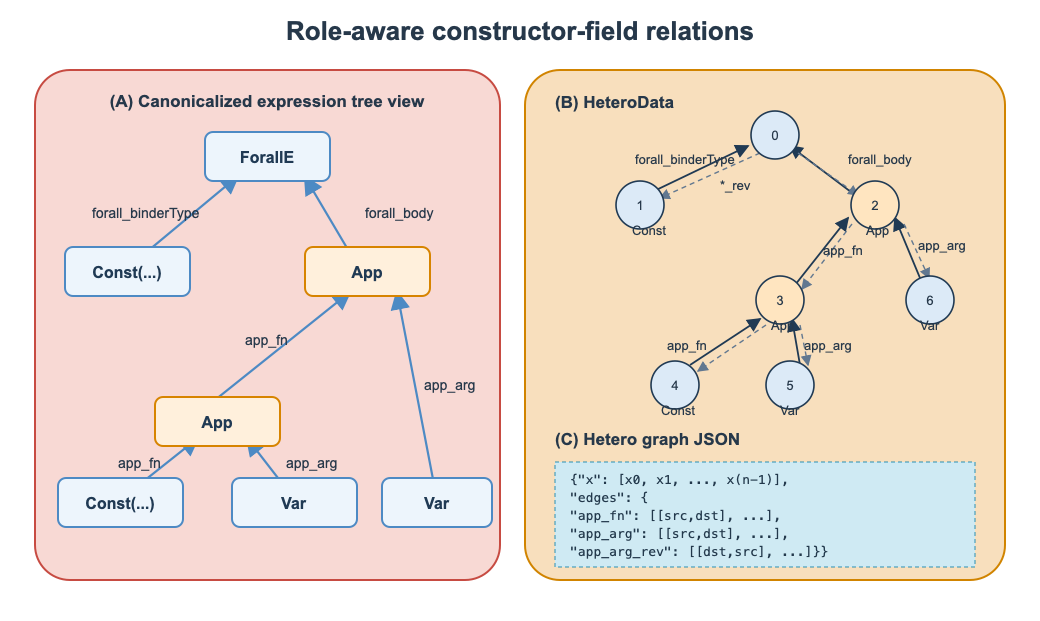}
  \caption{Role-aware directed multi-relational graph construction.
  The two-argument application uses two nested binary \texttt{App} nodes,
  each with one \texttt{app\_fn} and one \texttt{app\_arg} field.
  Each constructor field induces a distinct typed edge (child$\rightarrow$parent), and each forward
  relation is paired with an explicit reverse relation to enable direction-sensitive propagation
  without collapsing syntactic roles.}
  \label{fig:role_aware_relations_example}
  
\end{figure}

Canonicalization parameters are set independently of training and evaluation
data; the relation schema is illustrated in
Figure~\ref{fig:role_aware_relations_example}. The raw kernel expression is
retained alongside the transformed representation.

\paragraph{Binder rule and index handling.}
After recursively processing the type $A$ and body $b$ of
\texttt{ForallE}, the guard accepts exactly the outer constructors
$\{\texttt{BVar},\texttt{FVar},\texttt{MVar},\texttt{Sort},\texttt{Const}\}$
for $A$. The binder is removed when its variable does not occur in $b$.
The occurrence test starts at depth $d=0$ and detects \texttt{BVar}$(d)$;
it increments $d$ only when entering the body of \texttt{Lam},
\texttt{ForallE}, or \texttt{LetE}. Binder types and let values are visited
at the current depth. In the experimental preprocessing, deleting an unused
binder applies the standard capture-avoiding de Bruijn shift: while traversing
the body, an index $j$ is unchanged when it refers to a binder inside the
current traversal cutoff, and is replaced by $j-1$ when it refers to an outer
binder. The occurrence test and this shift are applied recursively through
applications, binders, let-expressions, metadata, and projections. The pass
repeats to a fixed point. For example,
\(
\forall x:\mathbb N,\;\forall y:\mathbb N,\;x=x
\)
becomes
\(
\forall x:\mathbb N,\;x=x
\), because the inner \texttt{BVar}$(1)$ references to $x$ are shifted to
\texttt{BVar}$(0)$ when the unused $y$ binder is removed.

\paragraph{CSE preprocessing.}
After the fixed rewrite sequence and binder-name conversion, CSE identifies
repeated non-constant subexpressions by structural keys and replaces them with
variable placeholder leaves. Repeated occurrences are stored as separate tree
nodes, with no shared-subtree pointers. Graph construction and CM both consume
this compressed tree; no DAG-to-tree expansion is required. Constant nodes
are never replaced. For example, $f\;\texttt{Nat}\;\texttt{Nat}$ remains two
\texttt{Const(Nat)} leaves under the two argument fields. The same pass is
used for queries and theorem statements, while the raw
\texttt{expr\_json} is stored separately.

\paragraph{Interaction with role-aware graph construction.}
After canonicalization and CSE, expressions use the fixed constructor-field
inventory in Table~\ref{tab:relation_inventory}.

\begin{table}[!t]
  \caption{Constructor-field relations used in our role-aware heterograph.}
  \label{tab:relation_inventory}
  \vskip 0.06in
  \centering
  \small
  \setlength{\tabcolsep}{4.5pt}
  \renewcommand{\arraystretch}{1.05}
  \begin{tabular}{ll}
    \toprule
    Constructor & Forward relations (child$\rightarrow$parent) \\
    \midrule
    \texttt{App}    & \texttt{app\_fn}, \texttt{app\_arg} \\
    \texttt{Lam}    & \texttt{lam\_binderType}, \texttt{lam\_body} \\
    \texttt{ForallE}& \texttt{forall\_binderType}, \texttt{forall\_body} \\
    \texttt{LetE}   & \texttt{let\_type}, \texttt{let\_value}, \texttt{let\_body} \\
    \texttt{MData}  & \texttt{mdata\_expr} \\
    \texttt{Proj}   & \texttt{proj\_struct} \\
    \bottomrule
  \end{tabular}
  
\end{table}

The table is the complete relation inventory: canonicalization may change graph
shape, but the inventory and its forward/reverse pairing remain fixed.

\subsection{Typeclass wrapper stripping}
\label{sec:appendix_wrapper_strip}

Lean elaboration frequently introduces explicit typeclass evidence arguments,
which inflate expression trees with instance subterms and obscure the
operator--operand skeleton used by retrieval.
Wrapper stripping removes selected instance-evidence subtrees from the retrieval
representation using fixed syntactic patterns.

\paragraph{Trigger.}
The reported implementation uses four explicit Nat-level patterns:
\texttt{LT.lt} with \texttt{instLTNat}, \texttt{LE.le} with
\texttt{instLENat}, \texttt{HAdd.hAdd} with \texttt{instAddNat}, and
\texttt{Dvd.dvd} with \texttt{instDvd}; the separate Nat
\texttt{OfNat.ofNat} pattern strips a literal wrapper. A rewrite is triggered
only when the type arguments and arity match and a recursive instance-subtree
search finds the listed suffix. Unsupported or ambiguous applications are
left unchanged.

\paragraph{Rewrite rule.}
When the trigger matches, we drop the explicit instance-evidence subtree and
rewrite the application into a canonical Nat operator form.
Table~\ref{tab:wrapper_strip_examples} lists representative Nat-level rewrites
for retrieval.

\begin{table}[!t]
\centering
\small
\setlength{\tabcolsep}{5pt}
\renewcommand{\arraystretch}{1.15}
\caption{Examples of Nat-level wrapper stripping for retrieval.}
\label{tab:wrapper_strip_examples}
\begin{tabular}{ll}
\toprule
Elaborated form & Canonical form \\
\midrule
\texttt{LT.lt Nat Nat.instLTNat x y}
& \texttt{Nat.lt x y} \\[2pt]
\texttt{LE.le Nat Nat.instLENat x y}
& \texttt{Nat.le x y} \\[2pt]
\texttt{HAdd.hAdd Nat Nat Nat Nat.instAddNat x y}
& \texttt{Nat.add x y} \\[2pt]
\texttt{OfNat.ofNat Nat (Lit(natVal k)) Nat.instOfNat}
& \texttt{Lit(natVal k)} \\
\bottomrule
\end{tabular}
\end{table}

This procedure covers Nat-level order, arithmetic, divisibility, and literal
coercions; other wrappers are left unchanged.

\subsection{Arithmetic normalization for small literals}

Arithmetic expressions involving small constant offsets often admit multiple
syntactic encodings in Lean, leading to fragmented tree structures for otherwise
similar goals.
To reduce this variance, we normalize a restricted class of small-literal
arithmetic patterns.

For natural numbers, additions by small constants
($1 \le k \le K_{\mathrm{lit}}$) are rewritten into a uniform successor-chain
representation, with the fixed implementation value $K_{\mathrm{lit}}=10$.
Larger constants and non-matching arithmetic forms are left unchanged.

By restricting normalization to small offsets, this step captures common local
shifts that frequently appear in rewrite-heavy proof states, while avoiding
uncontrolled expansion of large numerals or distortion of overall expression
shape.

%%%%%%%%%%%%%%%%%%%%%%%%%%%%%%%%%%%%%%%%%%%%%%%%%%%%%%%%%%%%%%%%%%%%%%%%%%%%%%%
% APPENDIX: Implementation Notes (restructured)
%%%%%%%%%%%%%%%%%%%%%%%%%%%%%%%%%%%%%%%%%%%%%%%%%%%%%%%%%%%%%%%%%%%%%%%%%%%%%%%

\section{Online Theorem Retrieval and Fusion Implementation}
\label{sec:appendix_retrieval_impl}

This section records implementation details of the online retrieval pipeline
in Section~\ref{sec:model_pipeline_fusion}: a frozen embedding matrix supplies
cosine scores, and $\mathcal C_{\mathrm{emb}}^K(e_q)$ denotes the
semantic shortlist used for CM reranking.

\subsection{Inputs, caching, and version consistency}
\label{sec:appendix_retrieval_inputs}

Theorem graphs are encoded offline, while the
query graph is built from the current proof-state goal and local context. The
embedding matrix, theorem
identifiers, and CM trees are aligned by frozen theorem order and use the same
preprocessing configuration and checkpoint as the query encoder.
The online query path does not use a recorded \texttt{exact} application or
append its inferred explicit-argument types.
For every proof-state query, the candidate pool is first restricted to
declarations visible in that state and excludes the parent declaration. All
Recall rankings and top-$K$ shortlist construction use this filtered pool.

\subsection{Embedding scoring and semantic shortlist construction}
\label{sec:appendix_retrieval_semantic}

At initialization, the complete theorem-embedding matrix is loaded and
row-normalized. Each online query is canonicalized, converted to a role graph,
encoded, and normalized. Eq.~(\ref{eq:full_library_scores}) evaluates its
cosine similarity against all theorem rows; the resulting rows are then masked
to the query's visible, non-parent candidate pool before sorting. This dense
scoring plus state-visible filtering specifies the R-DGCN encoder path;
reference-representation settings are given in
Appendix~\ref{sec:appendix_reference_encoders}. For a batch
of $B$ queries, the same computation is
$\mathbf R=\hat{\mathbf Q}\hat{\mathbf Z}_{\mathcal D}^{\top}
\in\mathbb R^{B\times|\mathcal D|}$; the encoder evaluation uses
$B=64$. Theorem embeddings are reused across queries.

The filtered scores are ordered in descending order, with frozen matrix row
order as the tie-break. The encoder-only mode returns the first $k$ entries for
Recall evaluation. The fused mode selects the first
$K=2000$ entries from the same filtered ranking and looks up their aligned CM
trees. Ties at the top-$K$ boundary are resolved by the same row order, so
candidate membership and final ranking are deterministic.

\subsection{CM reranking and fusion}
\label{sec:appendix_retrieval_prefix}

For each entry of $\mathcal C_{\mathrm{emb}}^K(e_q)$, we reuse its
cosine score and map it to $S_{\mathrm{emb}}=(S_{\mathrm{R\text{-}DGCN}}+1)/2$.
CM compares the query tree with the cached theorem tree. The weighted score
$0.7S_{\mathrm{emb}}+0.2S_{\mathrm{CM}}$ determines the final order, with
frozen theorem order breaking ties. Benchmark runs use $\beta=0$ and omit
identifier-overlap scoring. The optional identifier-assisted human-search mode
adds $0.1S_{\mathrm{Jac}}$ on the same semantic shortlist when a user explicitly
supplies an identifier. Only query encoding,
dense scoring, top-$K$ selection, CM, and final ordering are performed per query.

The CM reranking control in Table~\ref{tab:query_sensitivity} uses the same
state-visible embedding shortlist as the complete system. After the filtered
cosine ranking selects the first $2{,}000$ entries, CM alone scores and reranks
that fixed shortlist; the cosine scores are not included in the CM reranking order.
Thus the CM reranking and fused rows share candidate membership, so their difference
isolates the effect of combining embedding and CM scores on the same shortlist.

\subsection{Directed CM: implementation-level definition}
\label{sec:appendix_retrieval_cm}

This subsection specifies the directed CM feature used as the structural term
in our reranking score (Eq.~(\ref{eq:cm_def})). CM is a bounded, role-sensitive feature: it allows
\emph{query-side} collapse to tolerate elaboration-induced surface variation,
and it rewards theorem entries whose canonicalized operator/binder skeleton is
covered by the query.

\paragraph{Directional coverage and normalization.}
We compute a directional coverage score $\mathrm{CM}(T_q \Rightarrow T_c)\in[0,1]$ that measures how
much of the theorem tree $T_c$ can be covered by the query tree $T_q$ under query-side collapse.
The score is normalized by the theorem's total weight:
\[
S_{\mathrm{CM}}(T_q,T_c)
=
\frac{\mathrm{raw}(T_q \Rightarrow T_c)}{W(T_c)},
\qquad
W(T_c)=\sum_{v\in T_c} w(\ell(v)).
\]

\paragraph{Node weights and leaf matching.}
We use a fixed label-dependent weight function $w(\cdot)$:
$w(\texttt{App})=0.35$,
$w(\texttt{Lam})=w(\texttt{ForallE})=w(\texttt{LetE})=0.85$,
$w(\texttt{Const:*})=1.25$, $w(\texttt{Lit:*})=1.10$,
$w(\texttt{BVar:*})=w(\texttt{FVar})=w(\texttt{MVar})=0.70$, and default
weight $1$. Let $\mathcal{L}_c$ be the set of leaves in $T_c$, and let
$\mathcal{V}_c\subseteq\mathcal{L}_c$ contain the variable leaves
(\texttt{BVar}, \texttt{FVar}, and \texttt{MVar}) and leaves labeled
\texttt{Const:inst}, which represent typeclass evidence. A leaf in
$\mathcal{V}_c$ contributes its weight for any nonempty query subtree.
A leaf in $\mathcal{L}_c\setminus\mathcal{V}_c$ contributes its weight
if its label occurs in the query subtree, and zero otherwise.

\paragraph{Complete recursion, leaves, and ordered child coverage.}
Let $\mathrm{Match}(u,v)$ be the best matched weight for covering the theorem
subtree rooted at $v\in T_c$ using the query subtree rooted at $u\in T_q$.
Let $\mathrm{Labels}(u)$ be the set of labels occurring in the query subtree
rooted at $u$. If either subtree is absent, $\mathrm{Match}(u,v)=0$.
For nonempty subtrees,

\[
\mathrm{Match}(u,v)=
\begin{cases}
w(\ell(v)), & v\in\mathcal{V}_c,\\
w(\ell(v))\,\mathbf{1}[\ell(v)\in\mathrm{Labels}(u)],
  & v\in\mathcal{L}_c\setminus\mathcal{V}_c,\\
\max\!\left\{\displaystyle\max_{u'\in\mathrm{child}(u)}\mathrm{Match}(u',v),
 A(u,v)\right\}, & v\in T_c\setminus\mathcal{L}_c,
\end{cases}
\]
where $A(u,v)=0$ when $\mathrm{sim}(\ell(u),\ell(v))=0$, and otherwise
\[
A(u,v)=\mathrm{sim}(\ell(u),\ell(v))\,w(\ell(v))+C(u,v).
\]
For non-leaf nodes, $\mathrm{sim}=1$ for exact constructor labels and $0$
otherwise. For leaves in
$\mathcal{L}_c\setminus\mathcal{V}_c$, label comparison is exact; leaves in
$\mathcal{V}_c$ require no label comparison.

For $\mathrm{child}(u)=(u_1,\ldots,u_m)$ and
$\mathrm{child}(v)=(v_1,\ldots,v_k)$, $C(u,v)=0$ when either child list is
empty. Otherwise it is the ordered-subsequence dynamic program
$C(u,v)=\max(0,D_{m,k})$, with $D_{0,0}=0$, $D_{a,0}=0$,
$D_{a,b}=-\infty$ for $b>a$, and, for $a\geq1$ and $b\geq1$,
\[
D_{a,b}=\max\!\left(D_{a-1,b},\ D_{a-1,b-1}+\mathrm{Match}(u_a,v_b)\right).
\]
The first term skips a query child; the second aligns it to the next theorem
child, so every theorem child must be covered in order.

If either input tree is absent the score is zero; otherwise normalization uses
the theorem's total node-occurrence weight. Per-node label sets and weights
and pairwise matches are memoized.

\subsection{Fusion computation schedule}
\label{sec:appendix_retrieval_schedule}

Embedding scores first determine
$\mathcal C_{\mathrm{emb}}^K(e_q)$. The embedding scores of those entries are
then combined with their CM scores. Encoder-only retrieval directly returns
the cosine top-$k$ without invoking CM. The CM reranking control reuses
$\mathcal C_{\mathrm{emb}}^K(e_q)$ and invokes CM without an embedding score.

\section{Model and Training Implementation Notes}
\label{sec:appendix_model}

This section records implementation-level choices that affect reproducibility of the
graph encoder and the contrastive training procedure, including graph materialization conventions,
vocabulary construction, supervision organization, batching, negatives, and optimization.
High-level motivations are described in the main text; here we specify fixed procedures and
numerical settings.

\subsection{Relation inventory and graph materialization}
\label{sec:appendix_relations}

\paragraph{Relation coverage and directionality.}
The constructor-field inventory and its child-to-parent orientation are given in
Table~\ref{tab:relation_inventory}; every forward relation has a mirrored
reverse relation, yielding $\mathcal{R}^{\pm}$.

\paragraph{Database graph payload.}
Each theorem entry stores a fully materialized graph payload
(Appendix~\ref{sec:appendix_data_preprocess}); loading reconstructs its typed
adjacency lists from the fixed inventory.

\subsection{Node label normalization and vocabulary control}
\label{sec:appendix_vocab}

Node labels are standardized by a lightweight normalization that stabilizes symbol payloads while leaving
expression structure unchanged. This normalization is applied during graph construction and
during auxiliary structural computations (e.g., WL-guided negatives), so learned and symbolic components
operate on aligned labels.

The node-label vocabulary $\mathcal{V}$ is constructed by scanning the entire theorem corpus and collecting
all labels appearing in canonicalized and compressed expressions. We reserve a dedicated unknown token
\texttt{<UNK>} and map unseen labels at inference time to \texttt{<UNK>}, stabilizing embeddings under minor
library growth. The vocabulary is cached after construction and reused across training runs unless the
theorem corpus is regenerated.

\subsection{Training supervision and record-level splits}
\label{sec:appendix_train_data}

Training supervision combines original Mathlib tactic-trace records in
\texttt{train\_premise\_pos} with syntactically perturbed records in
\texttt{train\_perturb\_pos}. Each original record pairs the pre-tactic goal
expression with the premise used in the corresponding proof step.
Perturbations rewrite the query expression while retaining its premise label,
for example by injecting neutral elements such as $x+0$ or $x\cdot 1$.
The final R-DGCN and matched Transformer supervision pool contains 40,000
original pairs and 4,000 perturbed pairs. The loader uses $r=0.10$ to cap
perturbations by
$|\mathcal{D}_{\mathrm{pert}}|\le \frac{r}{1-r}|\mathcal{D}_{\mathrm{main}}|$;
the selected 4,000 pairs occupy $4{,}000/44{,}000\approx9.09\%$ of the pool.

Query expressions are materialized from the source trace; premise
expressions are read from \texttt{mathlib\_\allowbreak{}filtered.\allowbreak{}expr\_\allowbreak{}cse\_\allowbreak{}json}. The source
row identifier, parent-declaration name, and premise identifier are distinct
fields in the extraction records. The theorem library is shared across splits.

\paragraph{Train/validation split.}
After perturbation subsampling, we combine the selected records from
\texttt{train\_premise\_pos} and \texttt{train\_perturb\_pos}, retaining multiple
premise observations and perturbed queries associated with the same query
declaration. The training loader shuffles the combined record list using the
configured random seed. For $N$ records, the first $\lfloor0.9N\rfloor$ form
the training set and the remainder form the validation set, giving 39,600
training and 4,400 validation records. Validation is drawn from the same
mixed pool, with no restriction to original records. Split assignment operates
on individual records, so records with the same query declaration name can
occur in both partitions. Gradient updates use the training partition.

\subsection{Batching by node-count buckets}
\label{sec:appendix_bucket}

To stabilize training cost and make negative construction size-compatible, we batch examples using node-count
buckets derived from cached $n(e)$ after preprocessing. Each query is assigned to a bucket index
$\lfloor n(e)/w \rfloor$ with fixed width $w=25$, and each mini-batch is sampled entirely within one bucket.
This reduces variance in message-passing cost and prevents mixing extremely small and extremely large graphs.
The same bucket index is also used to sample additional same-bucket premises to enlarge the negative pool,
so that negatives remain structurally comparable rather than trivially unrelated.

\subsection{Encoder architecture: R-DGCN with dual pooling}
\label{sec:appendix_encoder_impl}

\paragraph{Directed per-relation message passing.}
The encoder stacks $L$ layers of a directed multi-relational GCN (R-DGCN) operating on the single node type
\texttt{expr} with multiple edge relations.
Each relation uses an independent linear transform and performs message passing along the directed edges
(source$\rightarrow$target), normalized by the \emph{target in-degree} (a left normalization).
We disable relation-level self-loops in these per-relation convolutions and instead inject self-information
through a separate root residual pathway.

\paragraph{Root residual, normalization, and nonlinearity.}
Let $\mathbf{X}^{(\ell)}$ be the node features at layer $\ell$.
After aggregating relation-specific messages (with a fixed inter-relation aggregator, \emph{sum} in our implementation),
we add a learnable root residual projection of $\mathbf{X}^{(\ell)}$ to the aggregated result.
Each layer then applies BatchNorm, ReLU, and dropout with a fixed rate.
This design provides a separate ``self'' channel when a node has sparse incoming
edges for a relation.

\paragraph{Graph-level embedding and similarity interface.}
Node features are initialized by an embedding lookup on discrete node-label ids.
After $L$ message-passing layers, we compute a graph embedding by concatenating mean pooling and an attention pooling
(as defined in the main text), followed by a two-layer projection MLP.

\emph{Dual pooling (mean + attention).}
We reuse the notation from Section~\ref{sec:model_pipeline_encoder}:
$\mathbf{z}_{\mathrm{mean}}$ captures the global shape of the canonicalized
role-aware graph, while $\mathbf{z}_{\mathrm{att}}$ weights selected nodes (e.g.,
constants, predicates, and literals) via an MLP-gated GlobalAttention mechanism.
Concretely, the attention gate assigns each node $v$ a scalar score $s_v$ (computed from $\mathbf{h}_v^{(L)}$) and normalizes it into attention weights $a_v$ via a softmax; this yields an attention-weighted summary $\mathbf{z}_{\mathrm{att}}$.
The exact pooling definitions are given in the main text.

\emph{Projection and normalization.}
The concatenated vector $[\mathbf{z}_{\mathrm{mean}};\mathbf{z}_{\mathrm{att}}]$ is mapped to the final embedding space by a lightweight two-layer projection MLP (with a ReLU nonlinearity), and the output is $L_2$-normalized to obtain $\hat{\mathbf{z}}$.
This normalization makes cosine similarity equivalent to a dot product, which simplifies both training (InfoNCE) and online scoring.

\subsection{Training objective and WL-guided structured negatives}
\label{sec:appendix_negative}

The encoder uses the temperature-scaled InfoNCE objective given in the main text
with $B=64$ and $\tau=0.07$. Query rows are grouped into node-count buckets of
width $25$. A training batch is drawn from one bucket; an incomplete bucket
batch is dropped. The candidate columns contain the $B$ in-batch rows
and up to $K_{\mathrm{extra}}=10$ additional premise rows sampled without
replacement from the same bucket. If fewer
than ten eligible rows exist, all are used; an empty pool contributes no extra
columns.

For query $i$, the negative pool removes every candidate whose fully qualified
premise identifier belongs to the known positive set $P_i$. Candidate columns
are deduplicated by premise identifier before WL classification, so repeated
rows for the same theorem do not create extra negative copies. The remaining
columns are classified by WL similarity
into easy $[0,0.30)$, hard $[0.30,0.70)$, and other. We sample up to $32$
negatives without replacement, targeting a $1{:}1$ hard/easy split (up to 16
from each group), then fill from the remaining groups in the order
easy, other, and any remaining non-positive columns. If a group is too small,
all of its available columns are used and no row is duplicated to reach the
target count. If $|P_i|>1$, all candidates in $P_i$ are positive columns and
the InfoNCE numerator is the log-sum-exp over that positive set; only the
remaining premise identifiers can contribute to the denominator as negatives.

\subsection{Optimization, early stopping, and training dynamics}
\label{sec:appendix_opt}

\begin{figure}[htbp]
  \centering
  \includegraphics[width=0.6\linewidth]{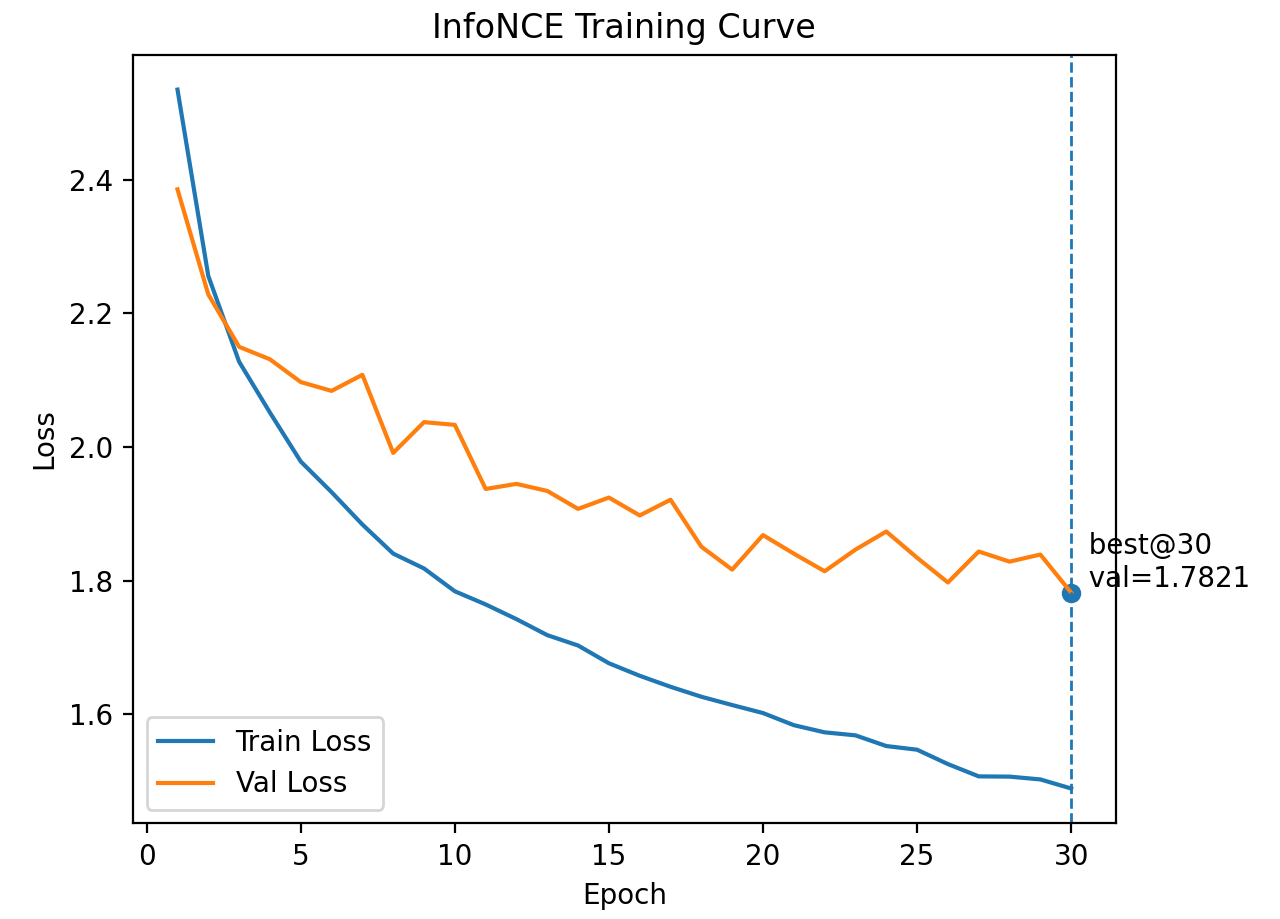}
  \caption{Training and validation loss curves for the temperature-scaled InfoNCE objective with structured negatives.}
  \label{fig:infonce_loss_curve}
  
\end{figure}

Optimization uses AdamW with a fixed initial learning rate and weight decay.
Gradients are clipped to a maximum $\ell_2$ norm of $1.0$. A plateau-based
scheduler monitors validation loss and reduces the learning rate when progress
stalls. Early stopping is enabled based on validation loss with a minimum number of epochs before activation
and a fixed patience window. The checkpoint achieving the lowest validation loss is selected and reloaded for
final evaluation. Figure~\ref{fig:infonce_loss_curve} visualizes per-epoch
training and validation losses for a representative run under the same
structured-negative InfoNCE setup. Validation loss drives the scheduler,
early stopping, and checkpoint selection.

\subsection{Reference encoder settings}
\label{sec:appendix_reference_encoders}

\paragraph{Structural encoder controls.}
\label{sec:appendix_structural_controls}
The directed untyped and role-only undirected controls use the same
supervision, batching, optimizer, training schedule, negative-sampling policy,
and evaluation protocol as R-DGCN.
Let $E_r$ and $E_{r^{\mathrm{rev}}}$ denote the forward and reverse edges for
constructor-field role $r$. The directed untyped GCN replaces the 22 typed
relations with
$E_{\uparrow}=\bigcup_r E_r$ and
$E_{\downarrow}=\bigcup_r E_{r^{\mathrm{rev}}}$, deduplicating ordered node
pairs within each channel. Child-to-parent and parent-to-child messages retain
separate transformations; constructor-field labels are merged within each
direction.

The role-only undirected control retains the eleven constructor-field roles
and bidirectional adjacency, but merges forward and reverse edges of each role
into one symmetric channel. It removes the direction-specific relation
distinction while preserving role identity.

\paragraph{Relation-agnostic tree encoder.}
The relation-agnostic tree encoder uses the same canonicalized expressions and tree nodes but
omits constructor-field relation types. Each node label is mapped to a learned
128-dimensional vector; child vectors are averaged, with a zero vector for a
leaf, then concatenated with the current label vector and passed through a
ReLU linear layer and a 64-dimensional output projection. Query and theorem
vectors are ranked by cosine similarity. The controlled run uses fixed seed
zero and no CM reranking.

\paragraph{Structural fingerprint.}
The fingerprint rescorer traverses the same preprocessed and CSE-compressed
expression tree. Its feature map contains counts of normalized node labels,
parent--child label bigrams, a WL histogram with height $h=1$, and log-scaled
node-count and tree-depth features. For each query $q$,
$\mathcal C_q^{\mathrm{fp}}=\mathcal C_{\mathrm{emb}}^{K}(e_q)$, with $K=2000$,
is the fixed R-DGCN top-2,000 shortlist used by both fingerprint rows in
Table~\ref{tab:controlled_references}. The vectorizer applies log-TF and
computes shortlist-local weights
\[
\operatorname{idf}_q(f)
=\log\!\frac{|\mathcal C_q^{\mathrm{fp}}|+1}
{\operatorname{df}_q(f)+1}+1,
\qquad
\operatorname{df}_q(f)
=\bigl|\{c\in\mathcal C_q^{\mathrm{fp}}:f\in\operatorname{supp}(c)\}\bigr|.
\]
Here $\operatorname{supp}(c)$ is the set of feature keys in candidate $c$'s
fingerprint. The query contributes feature keys to the vocabulary but is
excluded from the document count and document-frequency statistics. The same
IDF weights are applied to the query and candidate vectors, followed by
$L_2$ normalization and cosine scoring within $\mathcal C_q^{\mathrm{fp}}$.
The statistics are recomputed for each query's shortlist, rather than over
the full theorem library. The representation has no learned parameters;
the fingerprint + CM row combines its cosine score with CM on the frozen
shortlist.

\paragraph{Frozen sentence encoder.}
The frozen sentence baseline uses the pinned
\texttt{sentence-transformers/\allowbreak{}all-MiniLM-L6-v2} checkpoint without
fine-tuning. Each Lean statement is encoded as text, the output embedding is
$L_2$-normalized, and theorem entries are ranked by cosine similarity. Theorem
embeddings are precomputed once per evaluation run and query embeddings are
computed with the same checkpoint.

\paragraph{Capacity-matched role-sequence Transformer.}
The Transformer baseline serializes the canonicalized expression into a
deterministic depth-first sequence of constructor-role tokens. Its vocabulary
has 1,576 entries and sequences are truncated or padded to length 1,024. The
encoder has three Transformer layers with model width 96, four attention heads,
feed-forward width 224, dropout 0.30, sinusoidal positional encoding, and a
64-dimensional output projection followed by $L_2$ normalization. The model
has 400,576 trainable parameters, compared with 399,809 for R-DGCN. It is
trained with the same 44,000-pair supervision split (39,600/4,400), seed 42,
batch size 64, temperature 0.07, 32 structured negatives per query, AdamW
with learning rate $5\times 10^{-4}$ and weight decay $5\times 10^{-4}$, for
at most 30 epochs with six minimum epochs and patience five. Transformer-only
and Transformer+CM scores use the same fixed name-free scoring weights; CM is
an inference-time reranking term and does not change Transformer training.

\subsection{Model and training configuration}
\label{sec:appendix_train_config}

Table~\ref{tab:model_train_config} summarizes the key hyperparameters required to reproduce training and the
fixed online retrieval knobs used in evaluation.

\begin{table}[htbp]
  \caption{Final model, training, and online retrieval configuration.}
  \label{tab:model_train_config}
  \vskip 0.06in
  \centering
  \footnotesize
  \setlength{\tabcolsep}{4.0pt}
  \renewcommand{\arraystretch}{1.10}
  \begin{tabular}{ll|ll}
    \toprule
    Parameter & Value & Parameter & Value \\
    \midrule
    Encoder depth            & $3$ layers
      & Batch size              & $64$ \\
    Hidden dimension         & $64$
      & Node-count bucket width & $25$ \\
    Dropout                  & $0.30$
      & Maximum epochs          & $30$ \\
    \midrule
    Training objective       & InfoNCE (structured)
      & Temperature             & $0.07$ \\
    Negatives per query      & $32$
      & Hard/easy ratio         & $1{:}1$ \\
    WL depth $H$             & $3$
      & WL bins                 & $[0,0.30)$ / $[0.30,0.70)$ \\
    Extra pool $K_{\mathrm{extra}}$ & $10$
      & Pool size $M$           & $M=B+K_{\mathrm{extra}}$ \\
    \midrule
    Optimizer                & AdamW
      & Learning rate           & $5\times 10^{-4}$ \\
    Weight decay             & $5\times 10^{-4}$
      & Early stopping          & patience $5$, min $6$ epochs \\
    \midrule
    \multicolumn{4}{l}{\emph{Online retrieval (fixed)}} \\
    Library size $|\mathcal D|$ & $218{,}415$
      & CM shortlist size $K$ & $2000$ \\
    Embedding dimension & $64$
      & Fusion evaluation set & $\mathcal C_{\mathrm{emb}}^K(e_q)$ \\
    \bottomrule
  \end{tabular}
  
\end{table}

\paragraph{Inference-time note.}
The theorem matrix is loaded once and reused across queries. Online execution
encodes the query and scores the complete matrix; the fused mode additionally
selects its semantic top-$K$ and computes CM.

\subsection{Random-seed sensitivity analysis}
\label{sec:appendix_seed_sensitivity}

We evaluated five seeded checkpoints (42, 43, 44, 100, and 1000)
using the same 44,000-pair supervision split, 1,562-entry node vocabulary,
30-epoch budget, batch size 64, and learning rate $5\times10^{-4}$. Each
checkpoint was evaluated on the identical 6,104-query Test-B manifest with
cached theorem graphs; all runs completed with 6,104 result rows. The seed-42
checkpoint is the primary checkpoint used in the component tables. The CM reranking
control in Table~\ref{tab:query_sensitivity} is paired with this primary
checkpoint; the seed tables report the matched encoder-only and fused runs.

\begin{center}
\begin{minipage}[t]{0.48\linewidth}
\captionsetup{hypcap=false}
  \captionof{table}{R-DGCN-only seed sensitivity on Test-B (\%).}
  \label{tab:seed_sensitivity}
  \centering
  \scriptsize
  \setlength{\tabcolsep}{3.2pt}
  \renewcommand{\arraystretch}{0.95}
  \begin{tabular}{lrrrr}
    \toprule
    Seed & R@1 & R@5 & R@10 & MRR \\
    \midrule
    42 & 20.95 & 28.05 & 47.58 & 26.92 \\
    43 & 20.13 & 27.33 & 48.02 & 26.30 \\
    44 & 19.87 & 26.44 & 46.49 & 25.58 \\
    100 & 18.23 & 25.20 & 45.49 & 24.25 \\
    1000 & 18.66 & 25.84 & 46.30 & 24.85 \\
    Mean & 19.57 & 26.57 & 46.78 & 25.58 \\
    Std. & 1.11 & 1.14 & 1.02 & 1.07 \\
    \bottomrule
  \end{tabular}
\end{minipage}\hfill
\begin{minipage}[t]{0.48\linewidth}
\captionsetup{hypcap=false}
  \captionof{table}{R-DGCN system seed sensitivity on Test-B (\%).}
  \label{tab:seed_system_sensitivity}
  \centering
  \scriptsize
  \setlength{\tabcolsep}{3.2pt}
  \renewcommand{\arraystretch}{0.95}
  \begin{tabular}{lrrrr}
    \toprule
    Seed & R@1 & R@5 & R@10 & MRR \\
    \midrule
    42 & 29.51 & 41.84 & 64.40 & 37.91 \\
    43 & 23.26 & 34.53 & 58.39 & 31.54 \\
    44 & 24.13 & 34.01 & 55.41 & 31.61 \\
    100 & 31.45 & 41.50 & 63.06 & 39.05 \\
    1000 & 32.62 & 42.09 & 62.37 & 39.70 \\
    Mean & 28.19 & 38.79 & 60.73 & 35.96 \\
    Std. & 4.27 & 4.14 & 3.72 & 4.06 \\
    \bottomrule
  \end{tabular}
\end{minipage}
\end{center}

\end{document}

%% file: math_commands.tex
\usepackage{amsmath,amsfonts,bm}

\def\eqref#1{equation~\ref{#1}}
\def\1{\bm{1}}

\DeclareMathAlphabet{\mathsfit}{\encodingdefault}{\sfdefault}{m}{sl}
\SetMathAlphabet{\mathsfit}{bold}{\encodingdefault}{\sfdefault}{bx}{n}

%% file: authors.tex
\author{%
  {\bfseries
    Shu Miao\textsuperscript{1}\quad
    Zichen Wang\textsuperscript{1}\quad
    Anjie Dong\textsuperscript{2}\quad
    Yishan Wu\textsuperscript{3}\quad
    Zaiwen Wen\textsuperscript{1,\textdagger}\endgraf
  }\vspace{2pt}
  {\small
    \textsuperscript{1}Peking University\quad
    \textsuperscript{2}The Chinese University of Hong Kong, Shenzhen\quad
    \textsuperscript{3}Huawei Technologies Ltd.\endgraf
  }%
}

%% file: main.bbl
\begin{thebibliography}{33}
\providecommand{\natexlab}[1]{#1}
\providecommand{\url}[1]{\texttt{#1}}
\expandafter\ifx\csname urlstyle\endcsname\relax
  \providecommand{\doi}[1]{doi: #1}\else
  \providecommand{\doi}{doi: \begingroup \urlstyle{rm}\Url}\fi

\bibitem[Asher(2025)]{asher2025leanexplore}
Justin Asher.
\newblock Leanexplore: A search engine for lean 4 declarations.
\newblock \emph{arXiv preprint arXiv:2506.11085}, 2025.

\bibitem[Baanen(2022)]{baanen2022use}
Anne Baanen.
\newblock Use and abuse of instance parameters in the lean mathematical library.
\newblock \emph{arXiv preprint arXiv:2202.01629}, 2022.

\bibitem[Bansal et~al.(2019)Bansal, Loos, Rabe, Szegedy, and Wilcox]{bansal2019holist}
Kshitij Bansal, Sarah Loos, Markus Rabe, Christian Szegedy, and Stewart Wilcox.
\newblock Holist: An environment for machine learning of higher order logic theorem proving.
\newblock In \emph{International Conference on Machine Learning}, pages 454--463. PMLR, 2019.

\bibitem[Barras et~al.(1999)Barras, Boutin, Cornes, Courant, Coscoy, Delahaye, de~Rauglaudre, Filli{\^a}tre, Gim{\'e}nez, Herbelin, et~al.]{barras1999coq}
Bruno Barras, Samuel Boutin, Cristina Cornes, Judica{\"e}l Courant, Yann Coscoy, David Delahaye, Daniel de~Rauglaudre, Jean-Christophe Filli{\^a}tre, Eduardo Gim{\'e}nez, Hugo Herbelin, et~al.
\newblock The coq proof assistant reference manual.
\newblock \emph{INRIA, version}, 6\penalty0 (11):\penalty0 17--21, 1999.

\bibitem[Bauer et~al.(2023)Bauer, Petkovi{\'c}, and Todorovski]{bauer2023mlfmf}
Andrej Bauer, Matej Petkovi{\'c}, and Ljupco Todorovski.
\newblock Mlfmf: data sets for machine learning for mathematical formalization.
\newblock \emph{Advances in Neural Information Processing Systems}, 36:\penalty0 50730--50741, 2023.

\bibitem[Breitner(2024)]{breitner2024loogle}
Joachim Breitner.
\newblock Loogle!
\newblock \url{https://loogle.lean-lang.org/}, 2024.

\bibitem[De~Moura et~al.(2015{\natexlab{a}})De~Moura, Avigad, Kong, and Roux]{moura2015elaboration}
Leonardo De~Moura, Jeremy Avigad, Soonho Kong, and Cody Roux.
\newblock Elaboration in dependent type theory.
\newblock \emph{arXiv preprint arXiv:1505.04324}, 2015{\natexlab{a}}.
\newblock \doi{10.48550/arXiv.1505.04324}.
\newblock URL \url{https://arxiv.org/abs/1505.04324}.

\bibitem[De~Moura et~al.(2015{\natexlab{b}})De~Moura, Kong, Avigad, Van~Doorn, and von Raumer]{moura2015lean}
Leonardo De~Moura, Soonho Kong, Jeremy Avigad, Floris Van~Doorn, and Jakob von Raumer.
\newblock The lean theorem prover (system description).
\newblock In \emph{International Conference on Automated Deduction}, pages 378--388. Springer, 2015{\natexlab{b}}.

\bibitem[Ebner et~al.(2017)Ebner, Ullrich, Roesch, Avigad, and de~Moura]{ebner2017metaprogramming}
Gabriel Ebner, Sebastian Ullrich, Jared Roesch, Jeremy Avigad, and Leonardo de~Moura.
\newblock A metaprogramming framework for formal verification.
\newblock \emph{Proceedings of the ACM on Programming Languages}, 1\penalty0 (ICFP):\penalty0 1--29, 2017.
\newblock \doi{10.1145/3110278}.
\newblock URL \url{https://doi.org/10.1145/3110278}.

\bibitem[Gao et~al.(2024)Gao, Ju, Jiang, Qin, and Dong]{gao2024leansearch}
Guoxiong Gao, Haocheng Ju, Jiedong Jiang, Zihan Qin, and Bin Dong.
\newblock A semantic search engine for mathlib4.
\newblock \emph{arXiv preprint arXiv:2403.13310}, 2024.

\bibitem[Harrison(1996)]{harrison1996hollight}
John Harrison.
\newblock Hol light: A tutorial introduction.
\newblock In \emph{International Conference on Formal Methods in Computer-Aided Design}, pages 265--269. Springer, 1996.

\bibitem[Irving et~al.(2016)Irving, Szegedy, Alemi, E{\'e}n, Chollet, and Urban]{irving2016deepmath}
Geoffrey Irving, Christian Szegedy, Alexander~A Alemi, Niklas E{\'e}n, Fran{\c{c}}ois Chollet, and Josef Urban.
\newblock Deepmath-deep sequence models for premise selection.
\newblock \emph{Advances in neural information processing systems}, 29, 2016.

\bibitem[Kaliszyk et~al.(2017)Kaliszyk, Chollet, and Szegedy]{kaliszyk2017holstep}
Cezary Kaliszyk, Fran{\c{c}}ois Chollet, and Christian Szegedy.
\newblock Holstep: A machine learning dataset for higher-order logic theorem proving.
\newblock \emph{arXiv preprint arXiv:1703.00426}, 2017.

\bibitem[K{\"u}hlwein et~al.(2012)K{\"u}hlwein, van Laarhoven, Tsivtsivadze, Urban, and Heskes]{kuhlwein2012premise}
Daniel K{\"u}hlwein, Twan van Laarhoven, Evgeni Tsivtsivadze, Josef Urban, and Tom Heskes.
\newblock Overview and evaluation of premise selection techniques for large theory mathematics.
\newblock In \emph{International Joint Conference on Automated Reasoning}, pages 378--392. Springer, 2012.

\bibitem[Li et~al.(2024{\natexlab{a}})Li, Wang, He, Wu, Xu, and Wen]{li2024complexity}
Chenyi Li, Ziyu Wang, Wanyi He, Yuxuan Wu, Shengyang Xu, and Zaiwen Wen.
\newblock Formalization of complexity analysis of the first-order algorithms for convex optimization.
\newblock \emph{arXiv preprint arXiv:2403.11437}, 2024{\natexlab{a}}.

\bibitem[Li et~al.(2025{\natexlab{a}})Li, Wang, Bai, Duan, Gao, Hao, and Wen]{li2025blockopt}
Chenyi Li, Zichen Wang, Yifan Bai, Yunxi Duan, Yuqing Gao, Pengfei Hao, and Zaiwen Wen.
\newblock Formalization of algorithms for optimization with block structures.
\newblock \emph{arXiv preprint arXiv:2503.18806}, 2025{\natexlab{a}}.

\bibitem[Li et~al.(2025{\natexlab{b}})Li, Xu, Sun, Zhou, and Wen]{li2025kkt}
Chenyi Li, Shengyang Xu, Chumin Sun, Li~Zhou, and Zaiwen Wen.
\newblock Formalization of optimality conditions for smooth constrained optimization problems.
\newblock \emph{arXiv preprint arXiv:2503.18821}, 2025{\natexlab{b}}.

\bibitem[Li et~al.(2024{\natexlab{b}})Li, Sun, Murphy, Su, Li, Zhang, Yang, and Si]{li2024dl4tpsurvey}
Zhaoyu Li, Jialiang Sun, Logan Murphy, Qidong Su, Zenan Li, Xian Zhang, Kaiyu Yang, and Xujie Si.
\newblock A survey on deep learning for theorem proving.
\newblock \emph{arXiv preprint arXiv:2404.09939}, 2024{\natexlab{b}}.

\bibitem[Lu et~al.(2025)Lu, Emond, Yang, Chaudhuri, Sun, and Chen]{lu2025leanfinder}
Jialin Lu, Kye Emond, Kaiyu Yang, Swarat Chaudhuri, Weiran Sun, and Wuyang Chen.
\newblock Lean finder: Semantic search for mathlib that understands user intents.
\newblock \emph{arXiv preprint arXiv:2510.15940}, 2025.

\bibitem[mathlib Community(2020)]{mathlib2020}
The mathlib Community.
\newblock The lean mathematical library.
\newblock In \emph{Proceedings of the 9th ACM SIGPLAN International Conference on Certified Programs and Proofs}. Association for Computing Machinery, 2020.

\bibitem[Megill and Wheeler(2019)]{megill2019metamath}
Norman Megill and David~A Wheeler.
\newblock \emph{Metamath: a computer language for mathematical proofs}.
\newblock Lulu. com, 2019.

\bibitem[{Morph Labs}(2023)]{morph2023moogle}
{Morph Labs}.
\newblock Moogle: Semantic search over mathlib4.
\newblock \url{https://www.moogle.ai/}, 2023.

\bibitem[Moura and Ullrich(2021)]{ullrich2021lean4}
Leonardo~de Moura and Sebastian Ullrich.
\newblock The lean 4 theorem prover and programming language.
\newblock In \emph{International Conference on Automated Deduction}, pages 625--635. Springer, 2021.

\bibitem[Paliwal et~al.(2020)Paliwal, Loos, Rabe, Bansal, and Szegedy]{paliwal2020graphhol}
Aditya Paliwal, Sarah Loos, Markus Rabe, Kshitij Bansal, and Christian Szegedy.
\newblock Graph representations for higher-order logic and theorem proving.
\newblock In \emph{Proceedings of the AAAI Conference on Artificial Intelligence}, volume~34, pages 2967--2974, 2020.

\bibitem[Paulson(1994)]{paulson1994isabelle}
Lawrence~C Paulson.
\newblock \emph{Isabelle: A generic theorem prover}.
\newblock Springer, 1994.

\bibitem[Schlichtkrull et~al.(2018)Schlichtkrull, Kipf, Bloem, Van Den~Berg, Titov, and Welling]{schlichtkrull2018rgcn}
Michael Schlichtkrull, Thomas~N Kipf, Peter Bloem, Rianne Van Den~Berg, Ivan Titov, and Max Welling.
\newblock Modeling relational data with graph convolutional networks.
\newblock In \emph{European semantic web conference}, pages 593--607. Springer, 2018.

\bibitem[Selsam et~al.(2020)Selsam, Ullrich, and de~Moura]{selsam2020tabled}
Daniel Selsam, Sebastian Ullrich, and Leonardo de~Moura.
\newblock Tabled typeclass resolution.
\newblock \emph{arXiv preprint arXiv:2001.04301}, 2020.
\newblock \doi{10.48550/arXiv.2001.04301}.
\newblock URL \url{https://arxiv.org/abs/2001.04301}.

\bibitem[Tao et~al.(2025)Tao, Liu, Wang, and Xu]{tao2025premiseretriever}
Yicheng Tao, Haotian Liu, Shanwen Wang, and Hongteng Xu.
\newblock Assisting mathematical formalization with a learning-based premise retriever.
\newblock \emph{arXiv preprint arXiv:2501.13959}, 2025.

\bibitem[Wang et~al.(2017)Wang, Tang, Wang, and Deng]{wang2017deepgraph}
Mingzhe Wang, Yihe Tang, Jian Wang, and Jia Deng.
\newblock Premise selection for theorem proving by deep graph embedding.
\newblock \emph{Advances in neural information processing systems}, 30, 2017.

\bibitem[Wang et~al.(2025)Wang, Dong, and Wen]{wang2025treebasedlean4}
Zichen Wang, Anjie Dong, and Zaiwen Wen.
\newblock Tree-based premise selection for lean4.
\newblock In \emph{The Thirty-ninth Annual Conference on Neural Information Processing Systems}, 2025.

\bibitem[Yang et~al.(2023)Yang, Swope, Gu, Chalamala, Song, Yu, Godil, Prenger, and Anandkumar]{yang2023leandojo}
Kaiyu Yang, Aidan Swope, Alex Gu, Rahul Chalamala, Peiyang Song, Shixing Yu, Saad Godil, Ryan~J Prenger, and Animashree Anandkumar.
\newblock Leandojo: Theorem proving with retrieval-augmented language models.
\newblock \emph{Advances in Neural Information Processing Systems}, 36:\penalty0 21573--21612, 2023.

\bibitem[Yang et~al.(2024)Yang, Poesia, He, Li, Lauter, Chaudhuri, and Song]{yang2024formalreasoning}
Kaiyu Yang, Gabriel Poesia, Jingxuan He, Wenda Li, Kristin Lauter, Swarat Chaudhuri, and Dawn Song.
\newblock Formal mathematical reasoning: A new frontier in ai.
\newblock \emph{arXiv preprint arXiv:2412.16075}, 2024.

\bibitem[Zhu et~al.(2025)Zhu, Clune, Avigad, Jiang, and Welleck]{zhu2025leanhammer}
Thomas Zhu, Joshua Clune, Jeremy Avigad, Albert~Qiaochu Jiang, and Sean Welleck.
\newblock Premise selection for a lean hammer.
\newblock \emph{arXiv preprint arXiv:2506.07477}, 2025.

\end{thebibliography}
